\documentclass[lettersize,journal]{IEEEtran}
\usepackage{amsmath,amsfonts}
\usepackage{array}
\usepackage[caption=false,font=normalsize,labelfont=sf,textfont=sf]{subfig}
\usepackage{textcomp}
\usepackage{stfloats}
\usepackage{url}
\usepackage{verbatim}
\usepackage{graphicx}
\def\BibTeX{{\rm B\kern-.05em{\sc i\kern-.025em b}\kern-.08em
    T\kern-.1667em\lower.7ex\hbox{E}\kern-.125emX}}
\usepackage{balance}
\usepackage{multirow}
\usepackage{ifpdf}
\usepackage{xcolor}
\usepackage{soul}
\usepackage{cite}
\usepackage{hyperref}
\usepackage{graphicx}
\usepackage{caption}
\usepackage{lipsum} 
\usepackage{array}
\usepackage{amssymb}
\usepackage[usestackEOL]{stackengine}
\usepackage{tabto}
\usepackage{tabularx}
\usepackage{graphicx} 
\usepackage{color}
\usepackage{amsthm}
\usepackage{bm}

\newtheorem{lmm}{Lemma}

\usepackage[linesnumbered,ruled,vlined]{algorithm2e}
\let\oldnl\nl
\newcommand{\nonl}{\renewcommand{\nl}{\let\nl\oldnl}}
\SetKwInput{KwInput}{Input}
\SetKwInput{KwOutput}{Output}
\usepackage{algorithmicx, algpseudocode}
\usepackage{fixltx2e}
\usepackage{stfloats}

\usepackage{scalerel}
\usepackage{tikz}
\usetikzlibrary{shapes.geometric, arrows}
\usetikzlibrary{svg.path}
\usetikzlibrary{positioning}

\definecolor{orcidlogocol}{HTML}{A6CE39}
\tikzset{
  orcidlogo/.pic={
    \fill[orcidlogocol] svg{M256,128c0,70.7-57.3,128-128,128C57.3,256,0,198.7,0,128C0,57.3,57.3,0,128,0C198.7,0,256,57.3,256,128z};
    \fill[white] svg{M86.3,186.2H70.9V79.1h15.4v48.4V186.2z}
                 svg{M108.9,79.1h41.6c39.6,0,57,28.3,57,53.6c0,27.5-21.5,53.6-56.8,53.6h-41.8V79.1z M124.3,172.4h24.5c34.9,0,42.9-26.5,42.9-39.7c0-21.5-13.7-39.7-43.7-39.7h-23.7V172.4z}
                 svg{M88.7,56.8c0,5.5-4.5,10.1-10.1,10.1c-5.6,0-10.1-4.6-10.1-10.1c0-5.6,4.5-10.1,10.1-10.1C84.2,46.7,88.7,51.3,88.7,56.8z};
  }
}

\newcommand\orcidicon[1]{\href{https://orcid.org/#1}{\mbox{\scalerel*{
\begin{tikzpicture}[yscale=-1,transform shape]
\pic{orcidlogo};
\end{tikzpicture}
}{|}}}}

\usepackage{hyperref} 

\begin{document}
\title{\huge{A Collision-Free MAC Scheme for Improved Information Freshness in a Congested Platoon of Connected Vehicles
}}

\author{Mohsen Tajallifar \orcidicon{0000-0003-2889-730X}\,,
 Vahid Fooladi \orcidicon{0009-0005-5597-0041}\,, Vahid Rezaei \orcidicon{0000-0002-3899-5002}\,,~\IEEEmembership{Student Member,~IEEE}, Mohammad R. Abedi \orcidicon{0000-0003-4114-1339}\,,~\IEEEmembership{Student Member,~IEEE}, Mahdi Piri, 
Nader Mokari \orcidicon{0000-0001-5364-8888}\,,~\IEEEmembership{Member,~IEEE}, 
Hamid Saeedi \orcidicon{0000-0003-2706-228X}\,,~\IEEEmembership{Senior Member,~IEEE}, and
Nizar Zorba \orcidicon{0000-0003-2706-228X}\,,~\IEEEmembership{Senior Member,~IEEE}
\thanks{Vahid Fooladi, Vahid Rezaei, Mohammad R. Abedi, Mahdi Piri, and Nader Mokari are with the Department 
of Electrical and Computer Engineering, Tarbiat Modares University, Tehran, 14116, Iran (e-mail:\{mtajalli, v.fooladi,  vahid\_rezaei, mohammadreza\_abedi, mahdipiri,
nader.mokari\}@modares.ac.ir).}
\thanks{Hamid Saeedi is with the College of Engineering \& Technology, University of Doha for Science and Technology, Doha, Qatar
(e-mail: hamid.saeedi@udst.edu.qa). }
\thanks{Mohsen Tajallifar and Nizar Zorba are with the College of Engineering, Qatar University, Doha, Qatar
	(e-mail: \{mohsen.tajallifar, nizarz\}@qu.edu.qa). }
}
\markboth{IEEE Transactions on Vehicular Technology~2026}%
{Shell \MakeLowercase{\textit{et al.}}: A Sample Article Using IEEEtran.cls for IEEE Journals}

\maketitle

\begin{abstract}
The platooning of connected vehicles (CVs) is an effective method for traffic flow management in congested environments. However, the timely and reliable sharing of basic safety messages (BSMs) among platoon members is essential for ensuring both the safety and the efficiency of platooning operations. When CVs are connected through ad hoc networks, the timely delivery of BSMs is very challenging due to the randomness in medium access control (MAC) and may lead to collision, especially in congested networks. 
\textcolor{black}{Specifically, IEEE 802.11p standard uses small contention windows (CWs) for high-priority messages to satisfy the low delay requirement of safety applications. However, small CWs further increase the collision probability.} The proposed scheme dedicates each time slot to only one CV, and consequently, is collision-free. Since BSMs contain similar information of a CV, we adopt the age of information (AoI) as the performance metric. We derive mathematical expressions for the MAC delay and AoI of the collision-free scheme by proposing a two dimensional Markov model. We compare the performance of proposed scheme with IEEE 802.11p standard and another low-complexity random scheme. AoI, delay, and collision rate are evaluated by OPNET network simulator, which provides a realistic implementation scenario. Simulations results show that our collision-free scheme performs significantly better than IEEE 802.11p in congested networks. As an example, for a dense scenario where BSMs are generated every $10$ ms, AoI of collision-free scheme is about $50$ ms while those of IEEE 802.11p and random scheme are about $140$ and $150$ ms, respectively, which are assumed too high for safety consideratinos. Besides, the results show almost perfect match between mathematical derivations and results obtained by OPNET.
\end{abstract}


\section{Introduction}\label{introduction_sec}
\subsection{State-of-the-Art} 
According to the World Health Organization, one fatal traffic accident occurs every 24 seconds \cite{whoRoadTraffic}. The effort to achieve accident-free driving and to reduce road damage and traffic has led to the emergence of connected vehicles (CVs), which are enabled to communicate with each other. 
Vehicle-to-everything (V2X) technology characterizes communication between CVs. Vehicle-to-vehicle (V2V) communication is a type of V2X communication, wherein CVs generate, receive, or relay various types of messages among themselves \cite{abdelkader2021connected}. 
V2V communication is a crucial aspect of vehicular ad hoc networks (VANETs) \cite{6915495}. The goal of VANETs is to provide connectivity among vehicles to enable various safety, traffic efficiency, and infotainment applications. VANETs function in a distributed manner, with each vehicle acting as a node that autonomously receives, sends, and forwards information. CVs in VANETs exchange status information such as location, velocity, acceleration, and inter-vehicle distance in messages referred to as basic safety messages (BSMs) \cite{singh2022heterogeneous}. Delay minimization is indispensable for ensuring real-time, safe, and effective communication, allowing CVs to respond promptly to changing traffic conditions and potential hazards\cite{hasan2023prediction}. Message freshness is necessary in BSMs to ensure that the information is up-to-date. BSMs are broadcast periodically, and the information may become stale if not updated frequently enough. For example, if a CV suddenly changes its speed or direction, this information needs to be communicated as soon as possible to avoid collisions. Therefore, fresh messages are necessary in V2V communication. Age of information (AoI) is introduced to measure the freshness of BSMs at the receiver side \cite{kaul2011minimizing, parvini2023aoi, qi2024minimizing}, defined as the time difference between the generation and reception of information. Since timely delivery of BSMs in VANETs is critical, AoI is an important metric for evaluating the quality of service (QoS)\cite{yates2021age}.

\textcolor{black}{Traffic management and urban monitoring constitute key components of sustainable environments \cite{oubbati2025uav}. A well-established approach to managing traffic flow in congested scenarios is the platooning of CVs, wherein vehicles operate in a coordinated manner through V2V communication.} \textcolor{black}{One of the main challenges in VANETs is adapting to highly mobile vehicles, where the network topology may change rapidly due to high speeds or sudden maneuvers \cite{oubbati2018demand}. Platooning is employed to stabilize the network topology and mitigate the resulting impact.} The primary objective of platooning is to reduce the inter-vehicle gap, thereby increasing roadway capacity and reducing fuel consumption. Platooning also enhances traffic safety by minimizing accident risks. Moreover, efficient communication among platoon members enables better coordination during emergency braking, thereby reducing the likelihood of chain collisions \cite{darbha2018benefits, braiteh2024platooning}.

A suitable communication framework between CVs must be established to send BSMs for increased safety and traffic control. Developing a suitable V2V communication framework requires an efficient medium access control (MAC) scheme that minimizes collisions when many CVs transmit in a shared wireless medium. An efficient MAC scheme reduces channel access delays by optimizing transmission timing to meet real-time safety application requirements and enables efficient utilization of limited bandwidth by coordinating shared access among CVs.

Platooning requires frequent and reliable exchanges of BSMs. MAC protocols must ensure that BSMs are delivered promptly to maintain tight coordination between platoon members \cite{gonccalves2023relay}. MAC techniques enable vehicles to dynamically access the communication medium based on current channel availability, improving throughput and reliability in challenging environments. Collisions may lead to lost packets and delays, thereby affecting the platoon's stability and safety \cite{feraudo2024controlling}. Hence, effective MAC protocols are necessary to prevent BSM collisions between CVs in a platoon. Even minor miscommunications in tightly packed platoons can lead to severe accidents. Effective collision avoidance mechanisms ensure that CVs react appropriately to changes in speed, preventing crashes \cite{liu2023collision}. Besides, timely delivery of BSMs enables CVs to adjust their movements to maintain optimal distances, which is crucial for synchronized maneuvers such as lane changes and braking \cite{calafiore2020collision}. By implementing robust collision avoidance strategies, platooning can achieve its full potential, enhancing both roadway safety and transportation system efficiency.

There are several existing MAC schemes for wireless access in vehicular environments, such as IEEE 802.11p \cite{morgan2010notes}. IEEE 802.11p uses carrier-sense multiple access with collision avoidance (CSMA/CA) as the MAC protocol for V2V communications. In CSMA/CA, a CV listens to the channel to determine whether it is idle or busy. If the channel is idle, the CV is eligible to transmit data; if busy, the CV waits for a random backoff time before attempting to transmit again. The backoff time is chosen randomly from a range of values based on the number of previous failed transmission attempts, and if the channel remains busy after the backoff time, the vehicle repeats the backoff process until the channel becomes idle\cite{khairnar2013performance}. An upgrade in the CSMA/CA protocol is the use of request-to-send and clear-to-send (RTS/CTS) packets to limit the number of collisions \cite{karn1990maca, kartsakli2010threshold}. The transmitter and receiver first exchange RTS/CTS packets to reserve the channel for data transfer. Besides, RTS and CTS packets are sent at the basic data rate to ensure correct reception at receiving stations, resulting in some signaling overhead.

\textcolor{black}{Numerous mathematical models have been proposed for analyzing the CSMA/CA scheme \cite{wang2024analytical, li2023timeliness, Maatouk2020On}. However, existing CSMA models are primarily applicable to stochastic packet arrivals (most commonly Poisson-distributed) \cite{wang2024analytical, li2023timeliness} or to generate-at-will scenarios \cite{Maatouk2020On}. Consequently, applying these models to the case of periodic packet arrivals with fixed intervals may not be relevant, since the characteristics of the two scenarios differ fundamentally. In particular, Poisson-distributed arrivals are memoryless, whereas periodic arrivals are strictly memory-dependent. Moreover, the variance inherent in Poisson-distributed arrivals significantly impacts performance, while periodic arrivals exhibit no variance. In contrast, the generate-at-will model assumes that a fresh packet is generated only upon channel acquisition. As a result, the corresponding AoI behavior differs from periodical packet arrivals, since the generate-at-will model is idealized and does not account for information staleness caused by channel access delays. According to above, new mathematical models are needed to analyze the behavior of MAC schemes in periodical BSM arrivals.
}

\subsection{Our Contributions} 
As explained above, the CSMA/CA scheme suffers from two disadvantages that make it not the best choice for BSM transmission: 
\\- The waiting time for transmission is random and may lead to undesirable safety events if it is too long. This drawback may lead to large AoI values for BSMs, especially in congested networks, which are not acceptable for safety applications. 
\\\textcolor{black}{- IEEE 802.11p uses various contention window (CW) sizes based on the priority of applications. The smallest CW sizes are for delay-critical applications such as BSM dissemination, inevitably resulting in extremely high collision probability and low packet delivery ratio, which in turn adversely affects the AoI.} 

\textcolor{black}{To address these issues, a collision-free MAC scheme without random waiting time and contention-free for channel acquisition is proposed, 
which preserves the freshness of information even in congested networks, as indicated by considerably lower AoI values for BSMs compared to IEEE 802.11p.}
In this scheme, we assign each CV a dedicated number in a distributed manner, and the turn of transmission for each CV is determined based on this number. The order of transmissions is determined by the highest priority CV (HPCV) in each transmission. The HPCV is written in a short field of the transmitted packets, resulting in negligible signaling overhead, and all receiving CVs infer their turn accordingly. Each CV updates the HPCV during each transmission to maintain fairness. In this MAC scheme, each CV has a reserved turn for transmission, and therefore no collision will occur without any need for signaling. Additionally, since the order of transmission is known for each CV, the waiting time is not random. This is achieved at the expense of long idle times when traffic is low, but the proposed scheme performs much better than CSMA/CA in highly congested scenarios.

As the main objective is to observe the possibility of long delays in BSM transmission for different MAC schemes, we adopt AoI as the main performance evaluation metric. \textcolor{black}{We mathematically analyze the AoI by a novel 2D Markov chain model, as existing analytical models do not capture the charachteristics of the proposed MAC scheme with periodical packet arrivals.} We also demonstrate other performance metrics such as collision rate and outage probability to elaborate on various aspects of the proposed scheme.

Performance evaluation of different schemes may be impacted by various parameters at different network layers. Therefore, simulating only one layer, e.g., the MAC layer, may not reflect the actual behavior of the network. To accommodate practical implementation considerations, a simulator that implements all layers of the network, from the application layer to the physical layer, is needed. We simulate our scheme as well as two baseline schemes using the OPNET network simulator, which implements all network layers, resulting in outcomes very close to practical implementations \cite{walia2022comparative}. 

The main contributions and achievements of this paper can be summarized as follows:
\begin{itemize}
\item We suggest a collision-free MAC scheme for VANETs, which does not require signaling to acquire the shared channel. The collision-free scheme assigns a dedicated number to each CV and determines the turn of each transmission based on the associated number.
\item We present a Markov state model for the collision-free MAC scheme and obtain mathematical derivations for the MAC delay and the resulting AoI.
\item We implement the proposed scheme using OPNET, proposing a new node layer model and MAC process model.
\item We compare the performance of the proposed scheme with those of IEEE 802.11p and another random baseline scheme in terms of various metrics such as AoI, end-to-end (E2E) delay, and collision rate.
\item Simulation results show that the collision-free scheme significantly outperforms IEEE 802.11p in highly congested scenarios, while their performance is comparable in low congested scenarios. Specifically, when BSMs are generated every $10$ ms, the peak AoI of the collision-free scheme is about $50$ ms, while those of IEEE 802.11p and the random baseline schemes are about $140$ and $150$ ms, respectively.
\end{itemize}

\subsection{Related Works}

Following the introduction of the IEEE 802.11p standard in 2010 for V2V applications, significant research has focused on analyzing and simulating its performance in terms of latency and throughput in various scenarios \cite{eichler2007performance, liu2013insights, zheng2024c, ma2021sinr, kato2019study, almohammedi2021saturation}. In \cite{ma2021sinr}, the authors introduce a signal to interference plus noise ratio (SINR)-based model for evaluating QoS in IEEE 802.11p and IEEE 802.11bd-driven VANETs for safety-critical applications, accounting for channel access behavior, fading/shadowing models, and node geometry distributions, along with a comparative analysis of the two standards. In \cite{kato2019study}, the performance of the CSMA/CA protocol in inter-vehicle communication is evaluated, focusing on time efficiency and average frame delay. A performance analysis of steganography within vehicular networks is presented in \cite{almohammedi2021saturation} using a 2-D Markov chain model to analyze throughput, highlighting factors such as back-off timer freezing, packet arrival rate, buffer memory, and IEEE 802.11p specifications.

Recently, AoI has attracted attention as a performance metric for 802.11p. In \cite{baiocchi2021age}, the authors introduce two stochastic models (a node model and a network model) for AoI analysis in cooperative driving scenarios, while \cite{baiocchi2022age} proposes a mathematical framework to characterize and minimize AoI in CSMA networks through update rate control. \textcolor{black}{Later, Wang et al. \cite{wang2024analytical} put forward a stochastic hybrid systems (SHS)-based analytical model to alleviate the AoI in real-world CSMA networks with finite buffers, accounting for the collective effect of queueing and collisions on information freshness. Moreover, Wu et al. proposed a reinforcement learning-based adaptive contention window scheme in \cite{wu2024emergency} for IEEE 802.11p VANETs, with the purpose of enhancing the emergency message dissemination's reliability and freshness and directly accounting for vehicular safety communication's AoI-related performance.}

Designing effective MAC protocols for VANETs is challenging due to dynamic network topology and diverse service requirements. VANET MAC protocols are broadly categorized into contention-based (primarily IEEE 802.11-based) and contention-free (mainly TDMA-based) schemes. With IEEE 802.11p being the dominant standard, many enhancements have been proposed. For instance, \cite{feng2019enhancing} introduces a cooperative beaconing strategy to alleviate V2I beaconing overhead, while \cite{bazzi2018enhancing} proposes an enhanced CSMA/CA protocol using full-duplex transceivers for collision detection. In \cite{bakkourypackets}, an improved CSMA/CA-based packet aggregation algorithm is proposed, and \cite{cao2020adaptive} presents an adaptive high-throughput multichannel MAC protocol that uses data transmission requests/acceptance similar to RTS/CTS. Since 802.11p MAC does not guarantee reliable broadcasting, a hybrid access method is proposed in \cite{lei2021hybrid} for time slot reservation, and \cite{zhou2010novel} presents an adaptive distributed cooperative MAC that modifies the RTS/CTS mechanism. In \cite{li2020scmac}, a slotted contention-based protocol is introduced where each slot is divided into a reservation period (RP) and a transmission period (TP) to minimize delay.

TDMA-based mechanisms divide channels into uniform time slots and assign each node a unique slot. Researchers have explored this for VANETs \cite{almalag2012tdma, wu2015performance, omar2012vemac, yu2007self, zou2014near, bharati2013cah, liu2011adhoc, shahen2019cb, hu2020motion}. In \cite{almalag2012tdma}, a TDMA cluster-based MAC (TC-MAC) tackles challenges such as hidden terminals, mobility, and data rate limitations. An analytical model for an ad-hoc MAC protocol using time division is introduced in \cite{wu2015performance} with a Markov chain model to optimize frame length. The vehicular MAC (VeMAC) protocol in \cite{omar2012vemac} ensures efficient time slot allocation through the exchange of time slot status information, while \cite{hu2020motion} presents the motion prediction-based TDMA (MP-TDMA) protocol, which leverages vehicle movement data to reduce delays and collisions.

\textcolor{black}{Traffic management is key in sustainable environments, especially in highly dynamic environments with unpredictable mobility. Urban monitoring and providing robust communication links are main topics that need to be tackled for efficient traffic management. In particular, authors in \cite{oubbati2025uav} propose an unmanned aerial vehicle (UAV)-unmanned ground vehicle cooperative framework for urban monitoring that integrates reconfigurable intelligent surfaces (RIS) with artificial intelligence-driven optimization techniques. In addition, a novel disaster-response framework that integrates UAV-mounted RIS with high-altitude platform-enabled edge computing is proposed in \cite{alotaibi2025optimizing} to maintain robust connectivity despite unpredictable mobility patterns and energy constraints.}

\textcolor{black}{Platooning of CVs is another approach for efficient traffic management.} Various studies have proposed MAC protocols tailored for platoon-based V2V communications, addressing challenges of delay, reliability, and network dynamics. In \cite{balador2015reliable}, a token-based MAC protocol prioritizes CVs with older unsent data, while \cite{shao2015performance} introduces a connectivity-aware MAC protocol with a multi-channel reservation scheme. Incorporating control theory, \cite{wu2018observer} proposes an observer-based adaptive cruise control system integrated with a stochastic model, and \cite{aslam2018impact} analyzes the impact of platoon size on TDMA-based protocols. In \cite{huang2021platoon}, a multi-channel access scheme merging TDMA and CSMA is introduced, and \cite{won2021platooning} presents the concept of a ``virtual leader'' for managing long platoons. A TSN-like slot-based scheduler is proposed in \cite{feraudo2024controlling} to manage low latency and high reliability requirements.

The mentioned articles utilize tools such as Matlab, NS2, NS3, and OPNET for network analysis and modeling. NS2 is a widely used discrete event simulator, NS3 is a modular and scalable successor written in C++, and OPNET provides a graphical interface for comprehensive network performance analysis.

The related works and comparison with the proposed collision-free scheme are summarized in \autoref{table1}. The organization of the paper is as follows. In the next section, we introduce the system model and in Section III, the proposed MAC scheme is presented. In Section IV we propose the mathematical analysis while in Section V, the implementation framework using OPNET is discussed. Section VI presents the performance evaluation and conclusions are drawn in Section VII.

\begin{table*}[t]
	\caption{Summary of related works}
	\resizebox{1\textwidth}{!}{%
		\centering
		\begin{tabular}{|c|c|c|c|c|c|c|c|c|c|c|c|c|c|c|c|c|c|c|c|c|c|c|c|c|} \hline 
			\multirow{10}{*}{Reference} & \multirow{10}{*}{MAC} &  \multirow{10}{*}{\begin{tabular}[c]{@{}l@{}}\\ Collision\\ Possibility \end{tabular}}
			&  \multirow{10}{*}{\begin{tabular}[c]{@{}l@{}}Simulation \\ Software \end{tabular}}
			&  \multicolumn{20}{c|}{Parameters}& \multirow{10}{*}{\begin{tabular}[c]{@{}l@{}}Congestion \\ Control \end{tabular}}  \\  \cline{5-24}
			& & & & \rotatebox{90}{Throughput} & \rotatebox{90}{Channel access period} & \rotatebox{90}{Coverage} & \rotatebox{90}{Transmission delay} & \rotatebox{90}{Signaling overlead} & \rotatebox{90}{\begin{tabular}[c]{@{}l@{}} Average transmission \\ delay\end{tabular}} & \rotatebox{90}{Access interval} & \rotatebox{90}{Packet reception ratio} & \rotatebox{90}{Packet loss rate} & \rotatebox{90}{Packet arrival rate} & \rotatebox{90}{\begin{tabular}[c]{@{}l@{}} Missing direct safety \\ /update messsage \end{tabular}} & \rotatebox{90}{Channel utilization} & \rotatebox{90}{Collision rate} & \rotatebox{90}{\begin{tabular}[c]{@{}l@{}} Full-network coverage\\ delay \end{tabular}} & \rotatebox{90}{Average E2E delay} & \rotatebox{90}{Average waiting time} & \rotatebox{90}{\begin{tabular}[c]{@{}l@{}} Successful transmission \\ ratio \end{tabular}} & \rotatebox{90}{Peak of AoI} & \rotatebox{90}{AoI} & \rotatebox{90}{Outage Probability} & \\ \hline 
			\cite{wang2024analytical} & 802.11p & \checkmark & NS3 & $\times$ & $\times$ & $\times$ & $\times$ & $\times$ & $\times$ & $\times$ & $\times$ & $\times$ & $\times$ & $\times$ & $\times$ & $\times$ & $\times$ & $\times$ & $\times$ & $\times$ & $\times$ & $\checkmark$ & $\times$ & CSMA\\ \hline
			\cite{wu2024emergency} & 802.11p & \checkmark & Python & $\checkmark$ & $\times$ & $\times$ & $\checkmark$ & $\times$ & $\times$ & $\times$ & $\times$ & $\times$ & $\times$ & $\times$ & $\times$ & $\times$ & $\times$ & $\times$ & $\times$ & $\times$ & $\times$ & $\times$ & $\times$ & CSMA/CA\\ \hline
			\cite{cao2020adaptive} & 802.11p & \checkmark & Matlab& \checkmark & \checkmark & $\times$ & $\times$ & $\times$ & $\times$ & $\times$ & $\times$ & $\times$ & $\times$ & $\times$ & $\times$ & $\times$ & $\times$ & $\times$ & $\times$ & $\times$ & $\times$ & $\times$ & $\times$ & DTR/DTA\\ \hline 
			\cite{bakkourypackets} &  802.11p & \checkmark & Matlab & $\times$ & $\times$ & \checkmark & \checkmark & \checkmark & \checkmark & $\times$ & \checkmark & $\times$ & $\times$ & $\times$ & $\times$ & $\times$ & $\times$ & $\times$ & $\times$ & $\times$ & $\times$ & $\times$ & $\times$ & CSMA/CA\\ \hline 
			\cite{huang2021platoon} &  802.11p & \checkmark & Matlab & \checkmark & $\times$ & $\times$ & $\times$ & $\times$ & $\times$ & \checkmark & \checkmark & $\times$ & $\times$ & $\times$ & $\times$ & $\times$ & $\times$ & $\times$ & $\times$ & $\times$ & $\times$ & $\times$ & $\times$ & CSMA/CA\\ \hline 
			\cite{lei2021hybrid} &  802.11p & \checkmark & OPNET & \checkmark & $\times$ & $\times$ & $\times$ & $\times$ & $\times$ & $\times$ & $\times$ & \checkmark & $\times$ & $\times$ & $\times$ & $\times$ & $\times$ & $\times$ & $\times$ & $\times$ & $\times$ & $\times$ & $\times$ & Hybrid-based\\ \hline 
			\cite{zhou2010novel} &  802.11p & \checkmark & NS2 & \checkmark & $\times$ & \checkmark & $\times$ & $\times$ & $\times$ & $\times$ & $\times$ & $\times$ & $\times$ & $\times$ & $\times$ & $\times$ & $\times$ & $\times$ & $\times$ & $\times$ & $\times$ & $\times$ & $\times$ & CSMA/CA\\ \hline 
			\cite{li2020scmac} &  802.11p & \checkmark & Matlab & $\times$ & $\times$ & $\times$ & \checkmark & $\times$ & $\times$ & $\times$ & \checkmark & $\times$ & \checkmark & $\times$ & $\times$ & $\times$ & $\times$ & $\times$ & $\times$ & $\times$ & $\times$ & $\times$ & $\times$ & \begin{tabular}[c]{@{}l@{}} Slotted connection \\ based \end{tabular} \\ \hline 
			\cite{almalag2012tdma} &  TC-MAC & $\times$ & NS3 & $\times$ & $\times$ & $\times$ & $\times$ & $\times$ & $\times$ & $\times$ & $\times$ & $\times$ & $\times$ & \checkmark & $\times$ & $\times$ & $\times$ & $\times$ & $\times$ & $\times$ & $\times$ & $\times$ & $\times$ & TDMA\\ \hline 
			\cite{wu2015performance} &  \begin{tabular}[c]{@{}l@{}}Ad hoc \\ MAC \end{tabular} & \checkmark & Matlab & $\times$ & $\times$ & $\times$ & $\times$ & $\times$ & $\times$ & $\times$ & $\times$ & $\times$ & $\times$ & $\times$ & \checkmark & $\times$ & $\times$ & $\times$ & $\times$ & $\times$ & $\times$ & $\times$ & $\times$ & TDMA \\ \hline 
			\cite{omar2012vemac} &  VeMAC & $\times$ & Matlab & \checkmark & $\times$ & $\times$ & $\times$ & $\times$ & $\times$ & $\times$ & $\times$ & $\times$ & $\times$ & $\times$ & $\times$ & \checkmark & $\times$ & $\times$ & $\times$ & $\times$ & $\times$ & $\times$ & $\times$ & TDMA\\ \hline
			\cite{hu2020motion} & MP-TDMA & \checkmark & NS2 & $\times$ & $\times$ & $\times$ & \checkmark & $\times$ & $\times$ & $\times$ & $\times$ & $\times$ & $\times$ & $\times$ & $\times$ & $\times$ & \checkmark & $\times$ & $\times$ & $\times$ & $\times$ & $\times$ & $\times$ & TDMA\\ \hline
			Proposed& \begin{tabular}[c]{@{}l@{}}Collision- \\ free \end{tabular} & $\times$ & OPNET & $\times$ & \checkmark & $\times$ & \checkmark & \checkmark & \checkmark & $\times$ & $\times$ & \checkmark & \checkmark & $\times$ & $\times$ &  \checkmark & $\times$ & \checkmark & \checkmark & \checkmark & \checkmark & \checkmark & \checkmark & TDMA \\ \hline
			
		\end{tabular} %
	}
	
	\label{table1}
\end{table*}

\begin{figure}[h]
\centering
\includegraphics[width=8.5cm]{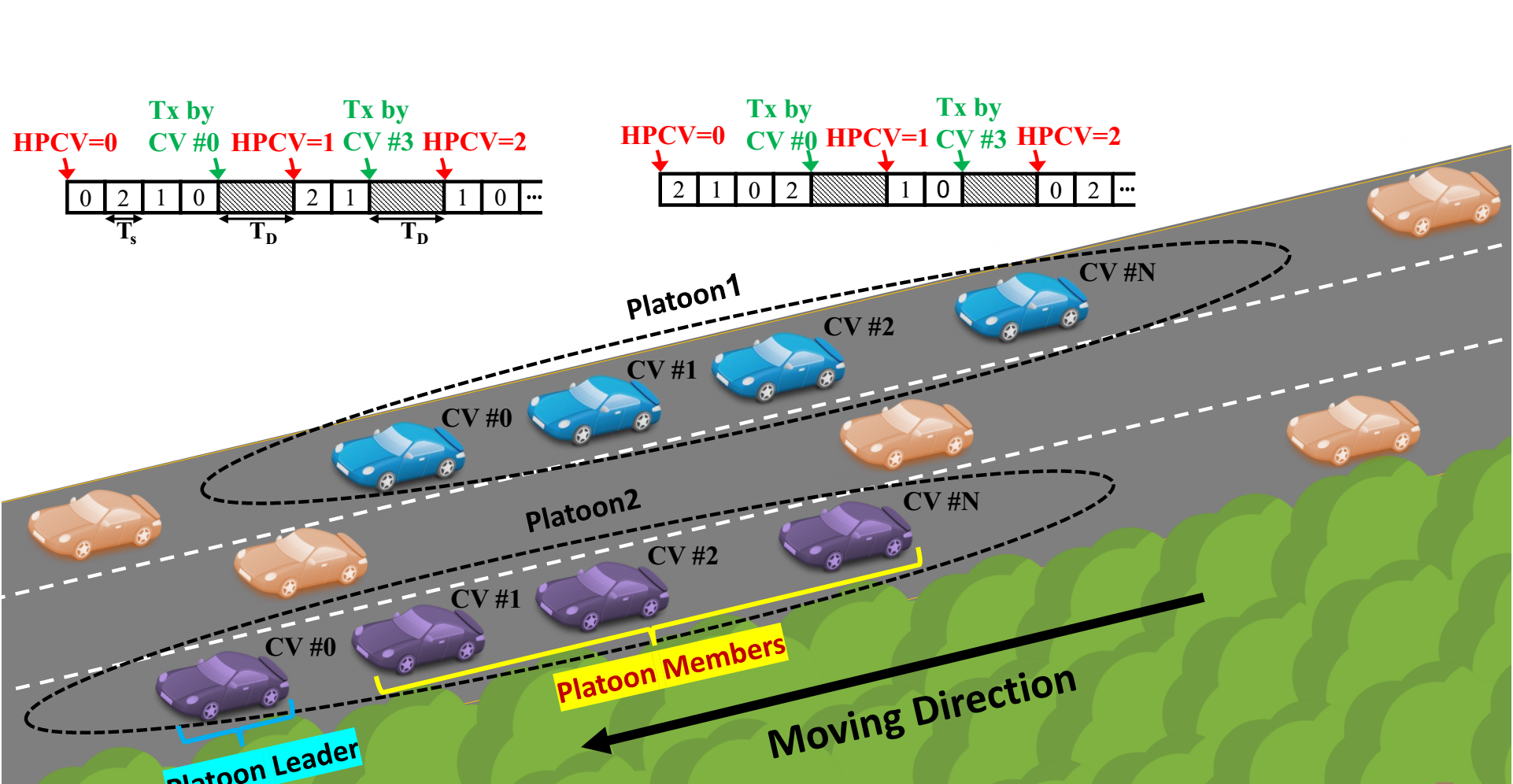}
\caption{A platoon consisting of a lead vehicle (CV $0$) and multiple following vehicles (CV $1$, CV $2$, ..., CV $N-1$). The lead vehicle in the platoon manages the platoon membership and ID assignment to the platoon members.}
\label{fig:sys_model}
\end{figure}

\section{System Model}
Suppose that a set of CVs are organized into a platoon, as illustrated in Fig.\ref{fig:sys_model}. The set of CVs is denoted by $\mathcal{V}=\{v_0,v_1,v_2,\dots,v_{N-1}\}$  where $N$ indicates the total number of CVs in the platoon. The platoon consists of a leader and members with IDs labeled from $0$ to $N-1$, with the leader controlling the speed and route for the platoon.

Each CV is equipped with a single antenna to send and receive BSMs. \textcolor{black}{The platoon topology is assumed stable, i.e., vehicles remain in a relatively fixed and short distance from each other. Therefore, all platoon members are assumed to be within the same communication range. All CVs are able to sense the radio channel and the BSM broadcast by each CV is sensed by all other CVs within the platoon.}

Each CV collects its status information at higher layers, generates a BSM, and delivers a BSM at every $T_B$ seconds to the MAC layer, wherein BSMs are buffered until the channel is granted for transmission. The BSMs are then delivered to the physical layer for transmission. Each BSM is assumed to be of $B$ bits length, including physical layer overheads. Since we are interested in AoI, we assume that buffers store at most one BSM. The buffer remains empty after a transmission and before the generation of a new BSM unless specifically stated otherwise. A new BSM is written over an old BSM when the channel is not granted for transmission of the old BSM.

\textcolor{black}{As vehicles move, several environemntal factors such as weather or urban obstructions may degrade the signal quality. Radio propagation characteristics such as signal attenuation, fading, and noise may hinder the correct delivery of BSMs. We model all radio propagation and physical layer losses into the packet loss at the MAC level. We assume a packet loss ratio \( P_e \), defined as the ratio of the unsuccessfully decoded BSMs to the total received BSMs. Given that all CVs are within the same radio range, each transmission is sensed by all other CVs in the platoon, even if some CVs are unable to correctly decode the sensed signal.} To ensure the reliability of BSM communication, we assume that all BSMs are transmitted with a basic data rate and code rate. When BSMs are sent with a constant data rate \( R \), the radio transmission delay of BSMs is constant and is given by \( T_D = \frac{B}{R}+T_I \), where $T_I$ is the length of inter message spaces required to compensate for propagation delay, synchronization error, and radio turnaround time of CVs. \textcolor{black}{This definition of $T_I$ is applicable to the broadcast of periodically generated BSMs. Nevertheless, the proposed MAC scheme is also capable of supporting unicast transmissions, wherein receiving CVs may return acknowledgments (ACKs) upon successful decoding. In such cases, the scheme accounts for ACKs by incorporating the corresponding overheads into $T_I$.}

The time between two consecutive transmissions is divided into a series of time slots, each with the duration $T_s$. The transmission turn for each CV is determined by the number of time slots after the end of the last transmission. Each CV is able to determine the end of the transmission time instant. Besides, each CV is equipped with a global navigation satellite system (GNSS) receiver, which provides slot-level synchronization among all platoon members.


In a platoon, the lead vehicle coordinates the communication schedule. The platoon leader is responsible for ID assignment to itself and all following CVs. Accordingly, the channel is granted for transmission to each CV at the time slot associated with its ID after the end of the last transmission, and each CV transmits its BSM if it has one buffered.

\textcolor{black}{Although it is applied to a platoon of CVs, the proposed scheme is not inherently limited to platoons. The key requirement of our scheme is the presence of a coordinating node (i.e., a central authority within a group of CVs). This node manages the allocation of dedicated transmission turns to avoid collisions. While in platoons the leader vehicle naturally serves this role, in more general CV scenarios the coordinating function could be carried out by either a roadside unit (RSU) acting as a temporary control node for CVs within its coverage or a cluster-head vehicle elected dynamically in ad hoc networks, where cluster-based architectures are already widely studied for VANETs.}
 
\section{The Collision-free MAC Scheme}\label{prelim_sec}

\tikzstyle{startstop} = [rectangle, rounded corners, minimum width=3cm, minimum height=0.5cm,text centered, text width=2.5cm , draw=black, fill=red!30]
\tikzstyle{io} = [trapezium, trapezium left angle=70, trapezium right angle=110, minimum width=3cm, minimum height=1cm, text centered, draw=black, fill=blue!30]
\tikzstyle{process} = [rectangle, minimum width=3cm, minimum height=0.5cm, text centered, draw=black, fill=white!30]
\tikzstyle{decision} = [diamond, minimum width=3cm, minimum height=0.25cm, text centered, draw=black, fill=white!30]
\tikzstyle{arrow} = [thick,->,>=stealth]

The collision-free scheme is a slotted access model wherein the number of time slots is deterministically determined based on the HPCV field in the last transmitted BSM and associated ID of each CV. Specifically, each station is assigned a unique identification (ID) number between $0$ and $N-1$. HPCV determines the ID of the most prioritized CV in the network in each transmission round.

In our scheme, the MAC sublayer of each CV performs four steps for a BSM transmission: 1) listening to the channel in order to detect a busy channel, 2) determining the end of transmission (EoT) time instant when a busy channel is detected, 3) determining the number of time slots based on the HPCV and associated ID of the CV, and setting from EoT a decreasing counter according to the number of time slots, and 4) listening to the channel and transmitting a BSM if the counter reaches zero and no transmission occurs in the meantime.

\begin{figure}[h]
	\centering
\begin{tikzpicture}[node distance=1.2cm,font=\small]
	\node (start) [process] {Listen to medium};
	\node (dec1) [decision, aspect=6, below of=start] {Busy channel detected?};
	\node (rect1) [process, below of=dec1] {Calculate $n$ based on HPCV and CV ID};
	\node (rect2) [process, below of=rect1,node distance=0.8cm] {Waiting time = $nT_s$};
	\node (rect3) [process, below of=rect2,node distance=1.6cm] {Set a counter};
	\node (rect4) [process, below of=rect3,node distance=1.2cm] {Listen to medium};
	\node (dec2) [decision, aspect=6, below of=rect4] {Busy channel detected?};
	\node (dec3) [decision, aspect=6, below of=dec2,node distance=1.5cm] {Counter expired?};
	\node (dec4) [decision, aspect=6, below of=dec3,node distance=1.5cm] {A message ready?};
	\node (rect5) [process, right of=rect4,node distance=4.5cm,rotate=90] {$n$ = $N$};
	\node (rect6) [process, below of=dec4] {Transmit the message $\&$ Update HPCV};
	\node (rect7) [process, right of=rect3,node distance=3.5cm,rotate=90] {Update HPCV};

	\draw [arrow] (start) -- (dec1);
	\draw [arrow] (dec1) -- node[anchor=east] {Yes} (rect1);
	\draw [arrow] (dec1) -- node[anchor=south] {No} + (3.8,0) |- (start);
	\draw [arrow] (rect1) -- (rect2);
	\draw [arrow] (rect2) -- (rect3);
	\draw [arrow] (rect3) -- (rect4);
	\draw [arrow] (rect4) -- (dec2);
	\draw [arrow] (dec2) -- node[anchor=east] {No} (dec3);
	\draw [arrow] (dec3) -- node[anchor=east] {Yes} (dec4);
	\draw [arrow] (dec4) -- node[anchor=east] {Yes} (rect6);
	\draw [arrow] (rect6)  -- + (-3.8,0) |- (rect1);
	\draw [arrow] (rect5) |- (rect2);
	\draw [arrow] (rect7) |- (rect1);
	\draw [arrow] (dec3) -- node[anchor=south] {No} + (-3.3,0) |- (rect4);
	\draw [arrow] (dec4) -| node[anchor=north] {No} (rect5);
	\draw [arrow] (dec2) -| node[anchor=north] {Yes} (rect7);
\end{tikzpicture}

\caption{Collision-free MAC Scheme Flowchart.}
\label{fig:Collision_Free}
\end{figure}
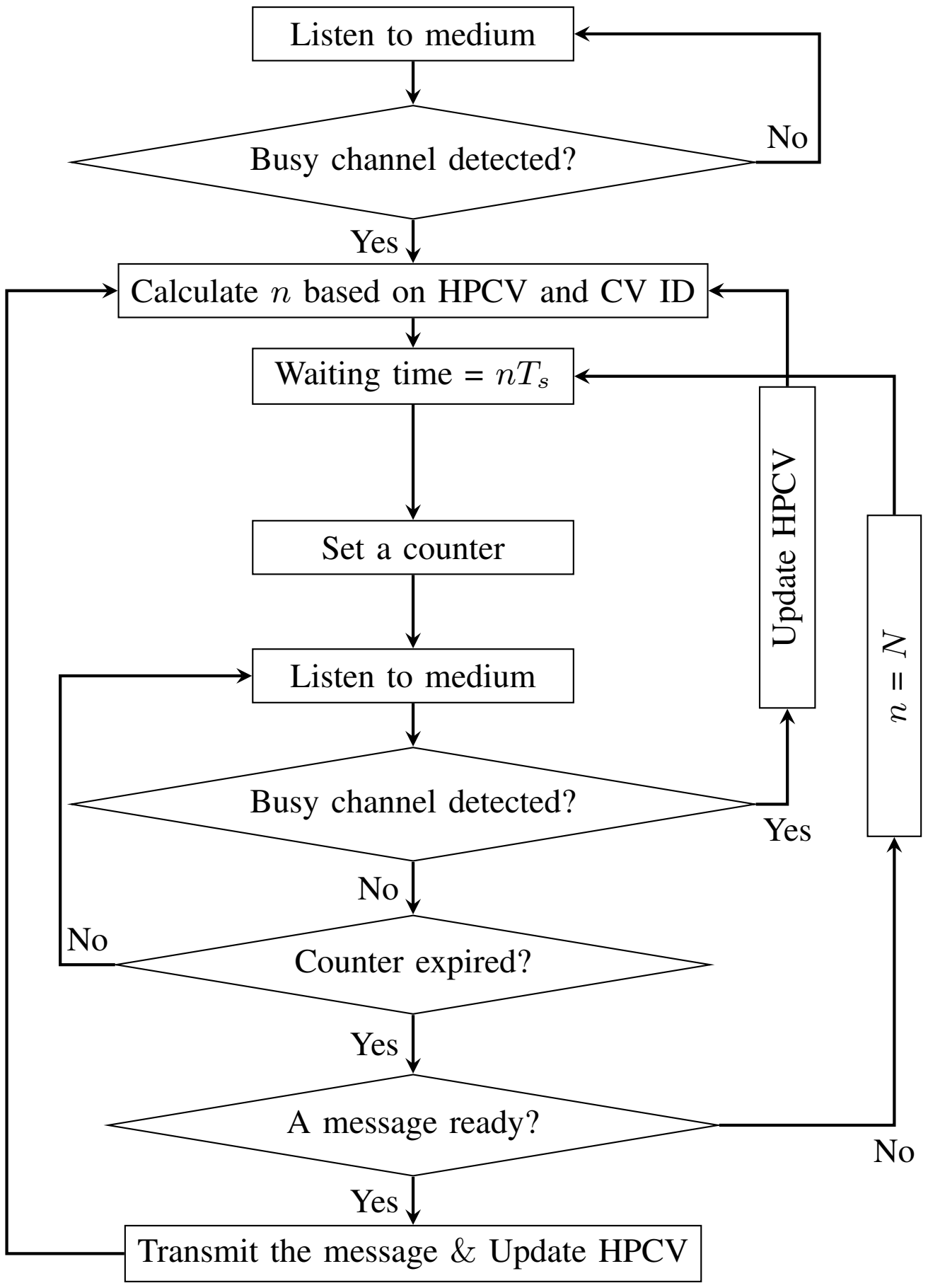

As in Step 3 of the procedure above and according to Fig. \ref{fig:Collision_Free}, CV $v_n$ determines the number of waiting time slots according to its ID number, i.e., $n$, and HPCV. For example, if HPCV is equal to $1$ and $n=5$, $v_n$ sets its counter to $5 - 1 = 4$ time slots. If no transmission occurs while the counter is expiring and $v_n$ has a BSM for transmission, $v_n$ increments the number in the HPCV field and transmits its BSM. In this case, updated HPCV is $2$, and therefore, $v_n$ should wait $4 - 2 = 2$ time slots before transmission in the new round. If the counter expires and $v_n$ has no BSM for transmission, $v_n$ sets its counter to $N$ time slots and repeats the procedure. Note that HPCV incrementation is performed in each transmission to ensure fairness among all platoon members.

Since all CVs receive the transmitted BSMs, the same HPCV is shared among platoon members. Besides, each CV is assigned a unique ID number. As a result, the number of waiting time slots for all CVs is unique in each transmission round, and consequently, no collision would occur. \textcolor{black}{Unfavorable channel conditions may hinder the successful delivery of BSMs. As a result, some CVs may fail to discover HPCV within the platoon, which could result in collisions due to mismatched HPCVs. To mitigate this issue and make the collision-free MAC scheme robust against wireless channel imperfections, CVs update their HPCV when they sense any signal propagation on the medium, even if they fail to successfully decode the received signal. This approach ensures that all CVs share the same HPCV, even if some CVs do not possess the latest transmitted BSM. Recall that since all platoon members are assumed to be within the same radio range, all CVs are supposed to be able to detect signal propagation.}

In the following, we address several practical considerations arising from the high dynamics of VANETs, including the management of the platoon when a CV joins or leaves, the access mechanism for signaling messages, and the synchronization of CVs within the platoon.

We utilize the control channel (CCH), shared among all vehicles in the platoon, for the transmission of signaling messages. All CVs within the same platoon access the CCH using a contention-based (i.e., random access) MAC protocol. The shared CCH is used for ID assignment and the number of CVs in the platoon, which are broadcast by the platoon leader to all platoon members. Additionally, platoon members report their status to the platoon leader through the CCH when joining or leaving the platoon.  \textcolor{black}{Since platoons typically consist of vehicles traveling along the same route and direction, highly frequent join/leave events are not the dominant operational mode. Therefore, our scheme is designed to work efficiently under the realistic assumption of dominant membership stability, while still supports dynamic events when they occur. Relative stability of the platoon implies that CCH messages are transmitted far less frequently than BSM exchanges within the platoon. Consequently, the CCH operates under low traffic conditions, even in congested scenarios or large platoons. Furthermore, it is well-known that contention-based schemes perform favorably in low-traffic regimes. Therefore, it is reasonable to assume that CCH messages are received reliably and in a timely manner. Besides, CCH traffic is sent with a low code rate and a low modulation index, which facilitates almost error-free reception of CCH messages.} \textcolor{black}{In non-platoon scenarios, the same principles are applicable, so that any RSU or cluster-head CV that is dynamically elected in the network manages CCH transmissions.}

A joining CV is appended to the platoon with the permission of the leader and through a joining procedure started by sending a “Hello” message from the joining CV to the leader followed by an “Accept-to-Join” message, which is broadcast by the leader and contains the ID of joining CV and updated number of all CVs in the platoon. Since it is assumed that all platoon members are within the same radio range, all CVs hear the leader and apply updated number of CVs in the next transmission round.

When a CV decides to leave the network, it sends a ``Goodbye" message to the leader. Since the transmission turn of the leaving CV will be left unused, the leader decrements the ID of all CVs that have ID numbers larger than the ID number of the leaving CV, and informs all new IDs by broadcasting an ID update message through CCH. All CVs apply new IDs in the first transmission round after ID update broadcast.

\textcolor{black}{Despite the implementation of CSMA/CA schemes, our MAC scheme requires slot-level synchronization accuracy. It has been demonstrated that the global positioning system (GPS) can provide the necessary fine synchronization accuracy \cite{hasan2018gnss, omar2012vemac, zou2014near, lim2016understanding, etsi2012its}. Consequently, we assume that all CVs are equipped with GPS receivers capable of providing a one pulse per second (1PPS) signal required for time synchronization. The platoon is assumed to operate with a clear sky view, ensuring the availability of sufficiently strong GPS signals. In situations where GPS signals are temporarily unavailable, such as when CVs travel under bridges or through tunnels, the onboard clocks in CVs can maintain synchronization with good precision for a limited period \cite{zou2014near, lim2016understanding, etsi2012its}. Beyond a certain threshold, the platoon leader may initiate a fallback to a contention-based MAC scheme, such as CSMA/CA, during periods of GPS signal loss \cite{etsi2012its}.}

\textcolor{black}{While the proposed scheme eliminates collisions and thereby improves reliability, this advantage comes at the cost of additional requirements compared to IEEE 802.11p. Specifically, each vehicle must be assigned a unique ID and perform a handshake with the platoon leader before becoming eligible for transmission, whereas in IEEE 802.11p any vehicle may transmit immediately in a fully distributed manner. Furthermore, our scheme relies on the platoon leader to periodically broadcast the total number of attached vehicles, introducing a level of centralization absent in IEEE 802.11p. Another critical requirement is synchronization: the collision-free property is achieved by slot-level synchronization among vehicles, which in practice necessitates GPS receivers, that are available in all new vehicles. IEEE 802.11p, in contrast, operates without such stringent synchronization and does not require GPS support. These limitations motivate future research toward MAC schemes that mitigate the overhead of ID management, reduce dependence on a central node, and relax synchronization requirements while preserving the collision-free operation and low AoI benefits of the proposed scheme.}

\begin{figure}[h]
	\centering
	\includegraphics[width=9cm]{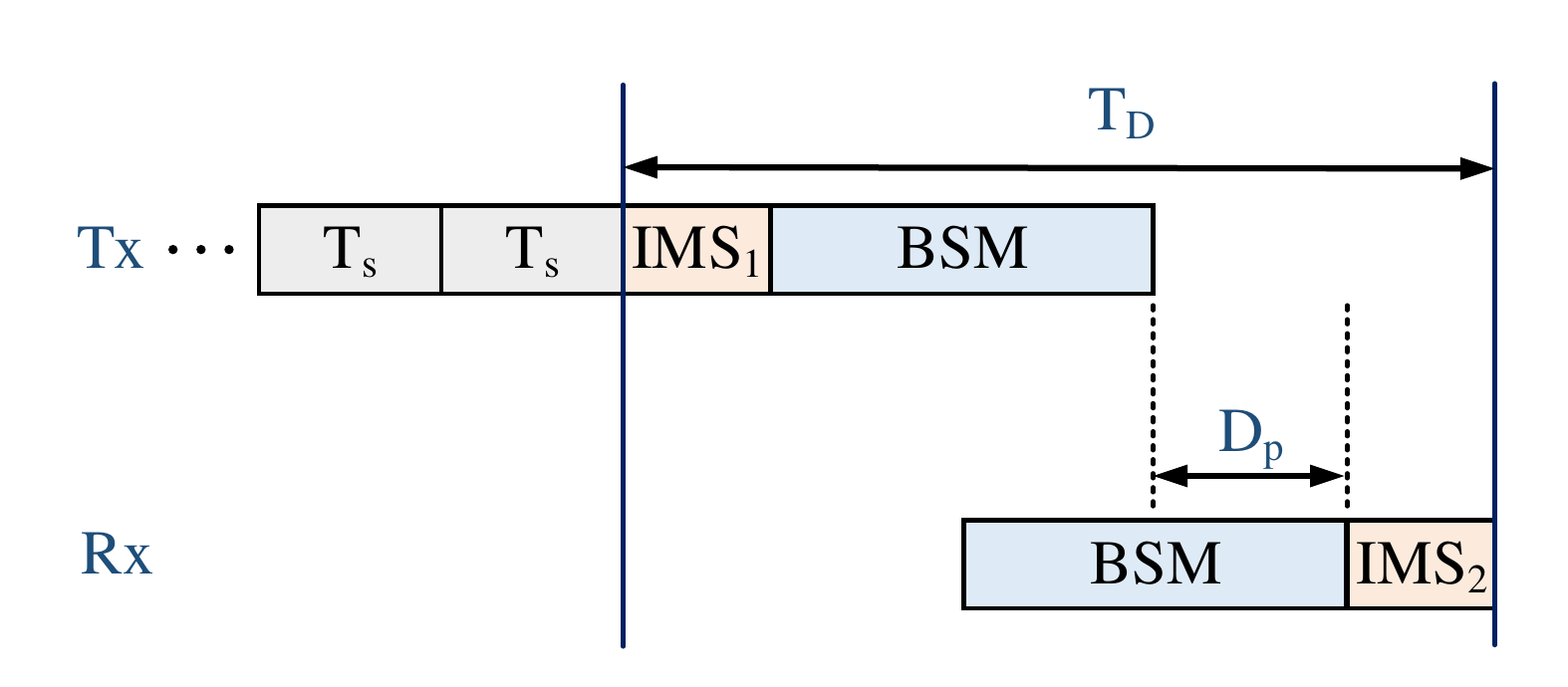}
	\caption{Network timing model.}
	\label{fig:timingmodel}
\end{figure}

\begin{figure}[!t]
	\centering
	\includegraphics[width=8cm]{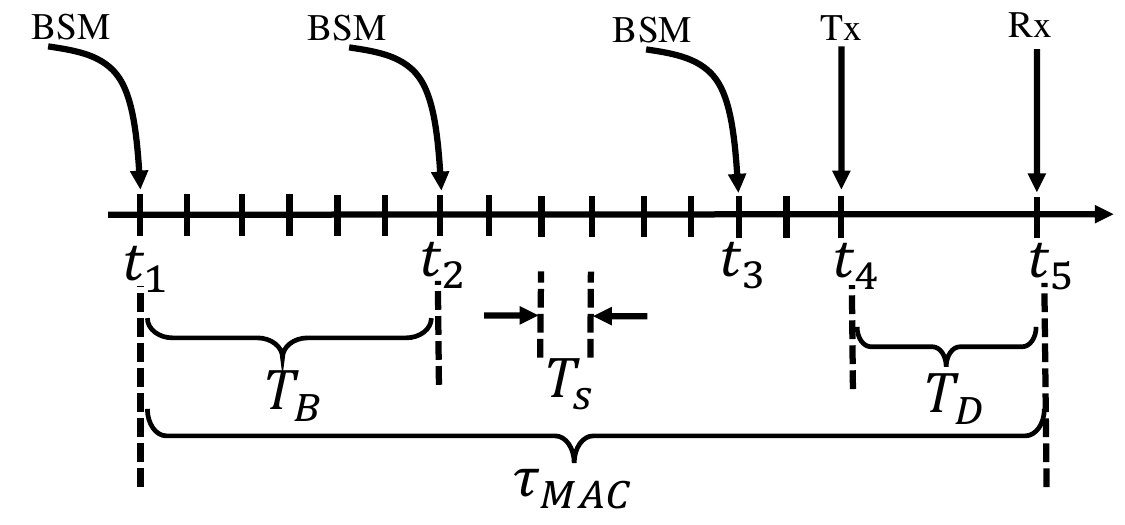}
	\caption{The relation between inter arrival time of BSMs and MAC delay.}
	\label{fig:mac_idle}
\end{figure}

\section{Network Timing Model}

The network timing model is required to manage the timing of communications among CVs. This model should ensure efficient, reliable, and timely data exchange, which is critical for safety applications and traffic management in VANETs.

Inter-frame spaces in IEEE 802.11 distributed coordination function are defined to compensate for several practical and physical implications such as propagation delay, device turnaround time, and synchronization errors. In a similar manner, we present our network timing model as illustrated in Fig. \ref{fig:timingmodel} to account for these implications.


\textcolor{black}{According to Fig. \ref{fig:timingmodel}, we incorporate two inter-message spaces (IMS), one before and one after a BSM transmission. The first IMS (IMS1) is employed to compensate for synchronization inaccuracies, propagation delay, and the transmitting CV turnaround time. GPS signals provide synchronization accuracy up to a certain level, which should be taken into account for the correct operation of our MAC scheme. In particular, synchronization via GPS signals comes with a jitter of at most $100$ ns. Therefore, IMS1 should be long enough to cover the maximum synchronization jitter among different CVs, that is, $200$ ns. Besides, CVs experiencing severe synchronization errors or having the wrong value of HPCV may misinterpret the network timing and initiate transmitting when they are not eligible. Such transmissions are received by the eligible CV after a propagation delay. Hence, IMS1 provides adequate time for an unordered transmission to reach the eligible CV.} IMS1 should also compensate for the transmitting CV turnaround time to switch from reception mode to transmission mode.
The second IMS (IMS2) employed to compensate for the receiving CV turnaround time to prepare for a new reception or transmission, and for a tolerance that accounts for variances in various devices within the network.

Transmission delay $T_D$ is defined as the interval between the instant when the transmitting CV becomes eligible for transmission and the instant when all CVs in the network are prepared for a new round of transmission. According to the above, after IMS 1, the CV is prepared for transmission and the first bit of BSM reaches the receiving CVs after at most the maximum propagation delay ($D_p$) in the network. When the receiving CVs received the whole transmitted BSM and after IMS 2, all CVs are prepared for a new round of transmission. Hence, $T_D$ is obtained as the summation of all aforementioned intervals.

\textcolor{black}{Note that the network timing model in Fig.  \ref{fig:timingmodel} is valid only for broadcast transmission. For unicast transmission, each receiving CV may send its ACK upon successful decoding. Therefore, all CVs may expand $T_D$ to incorporate the associated delay in the timing model.}

\section{Mathematical Analysis}\label{math_sec}

In this section, we mathematically analyze the performance of the collision-free MAC scheme in terms of AoI. Although the proposed MAC scheme provisions a deterministic access decision, inherent randomness remains in the network due to several sources.

Firstly, weak propagation conditions may result in decoding errors at the receiving CVs. However, AoI depends on the successful delivery of BSMs. Specifically, when a CV fails to correctly decode a BSM, its AoI increases until at least the next transmission round. Therefore, although the access decisions are made deterministically, the resulting AoI at each CV is stochastic.

Secondly, we assume no restrictions on the initial packet generation times among different CVs. Consequently, the relative time differences between the packet generation instants of different users are random. Since the order of packet transmission is determined based on CV IDs and HPCV, these initial conditions significantly influence the resulting MAC delays. For example, for two CVs with consecutive transmission turns, the MAC delay of the first CV highly depends on whether its BSM is generated sooner or later than the second CV, and vice versa. Furthermore, when a CV joins or leaves the network, the order of packet transmission relative to the time differences among the different CVs changes, introducing additional randomness into the network.

Thirdly, it can be readily observed that the proposed MAC scheme is applicable to other packet generation models, such as the Poisson distribution. However, it should be noted that the mathematical derivations for AoI must be obtained separately for each model.

Let's focus on Fig. \ref{fig:mac_idle} as an exmaple where a number of BSMs are generated at the moments $t_1$ to $t_3$, the last generated BSM is successfully transmitted by the transmitting CV at the moment $t_4$, and is received at the receiving CV at the moment $t_5$. The AoI at the time instant $t>t_5$ is defined as $t - t_3$, which can be restated as $(t-t_5) + (t_5 - t_1) + 2T_B$, wherein the first term is the elapsed time after the reception of the BSM, the second term is the MAC delay, and the third term is the number of BSM renewals. Therefore, the AoI can be fully characterized by the MAC delay, which we analyze in the following part.

\begin{figure}[h]
	\centering
	\includegraphics[width=9cm]{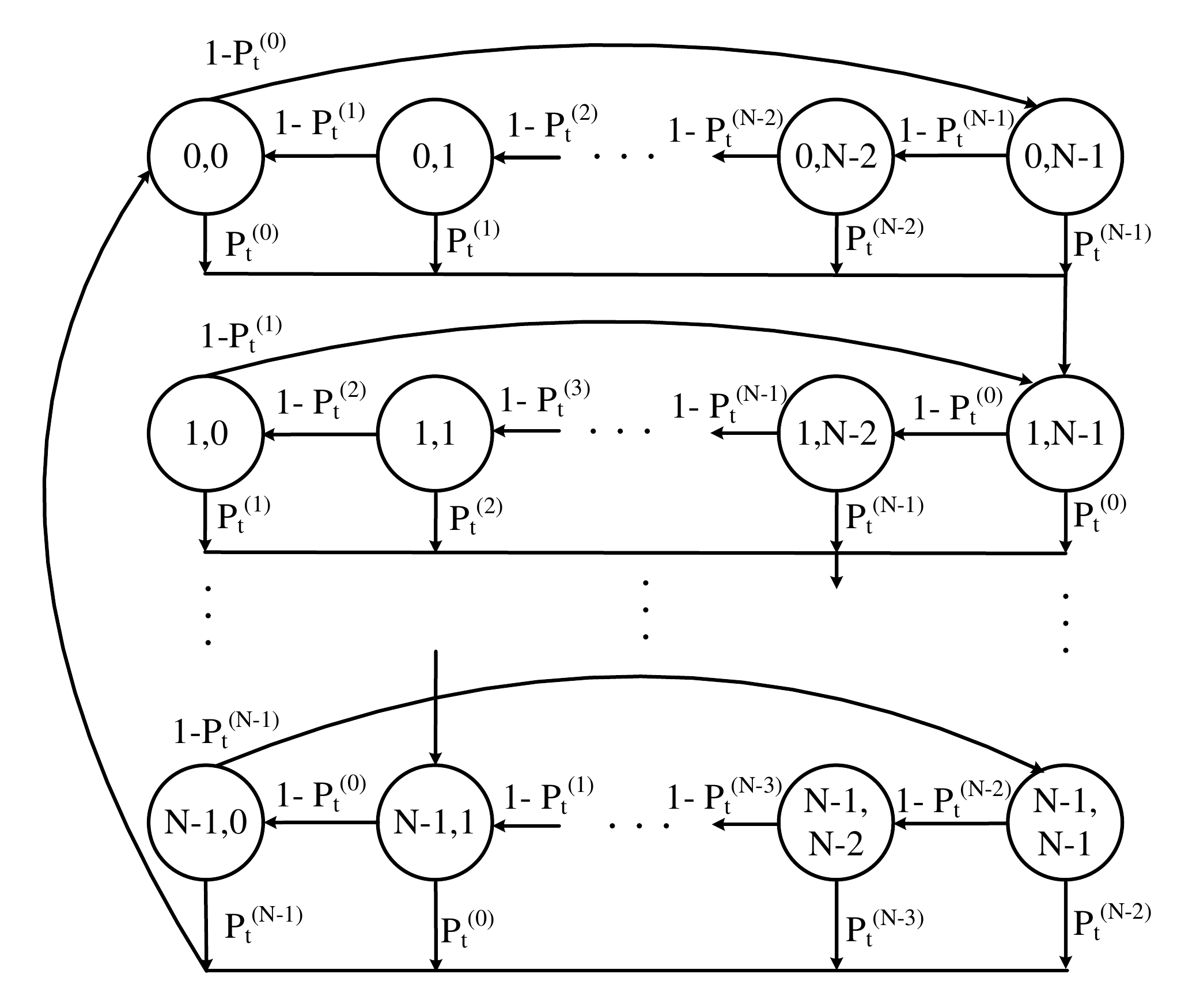}
	\caption{Markov state model of the collision-free scheme.}
	\label{fig:markov}
\end{figure}

Collision-free MAC scheme assigns each station a unique ID, and the transmission turn is determined by that ID. In each transmission round, the HPCV is specified in the last successfully transmitted BSM. Therefore, each station waits at most $N-1$ time slots, depending on the difference of its ID and HPCV. In each time slot, the transmission turn is determined by the remaining number of time slots and HPCV. This situation is modeled by a two-dimensional (2D) Markov state model, as illustrated in Fig. \ref{fig:markov} for the CV with ID $0$, which we denote by CV $0$. The same reasoning is applicable to other CVs due to the symmetry between CVs.

\textcolor{black}{Note that the proposed model is motivated by the conventional 2D Markov chain models used to analyze IEEE 802.11 CSMA/CA networks. In those models, the two dimensions correspond to the retransmission stage and the backoff counter, thereby capturing the stochastic nature of contention-based access. In contrast, the dimensions of our model represent the deterministic scheduling process under the collision-free MAC scheme, where the station ID and the HPCV jointly determine the transmission opportunity. Thus, while inspired by the classical 802.11 analysis framework, our model adapts the methodology to a collision-free context, retaining analytical tractability while accurately characterizing the predictable channel access behavior of the proposed scheme.}

According to Fig. \ref{fig:markov}, each row of the 2D Markov state model corresponds to states with the same HPCV and different remaining time slots, while each column corresponds to states with the same remaining number of time slots and different HPCVs. Specifically, state $(k,n)$ indicates that the HPCV is equal to $k$ and the CV has to wait $n$ time slots before transmission if the channel is idle in all waiting time slots. At a given state \((k,n)\), there are only two possible events during a time slot that trigger a state transition:
\begin{itemize}
\item Idle channel, that is, there is no transmission on the channel by any CV. When the channel is idle, the HPCV does not change, but the number of remaining time slots is decremented. As a result, the CV transits from state \((k,n)\) to state \((k,n-1)\).
\item Busy channel, that is, there is a transmission on the channel by any CV. When the channel is busy, some CVs may fail to successfully decode the transmitted BSM due to channel propagation imperfections. Therefore, to avoid mismatching HPCVs among different CVs, all CVs should increment their HPCV after a busy channel, whether they successfully decode the incoming BSM or not. The number of remaining time slots after the HPCV update is determined based on the difference between the CV ID and HPCV. As a result, CV \(0\) transits from state \((k,n)\) to state \((k+1, N-(k+1))\) when the channel is busy.
\end{itemize}

 CV $0$ is eligible for transmission when it is at state $(k,0)$ and has a BSM to transmit. The probability of this event is denoted by $P_{\rm t}^{(k)}$. When there is no bufferd BSM, CV $0$ goes to least priority state, that is $(k, N-1)$.

To find the transition probabilities, we note that when CV $0$ is at state $(k,n)$, it has to wait $n$ time slots before transmission. Meanwhile, CV $N-n$ is eligible for transmission at that time slot. The situation where CV $N-n$ is eligible when HPCV is equal to $k$ resembles the situation where CV $0$ is eligible when HPCV is equal to $k+n$. Hence, when CV $0$ is at state $(k,n)$, the probability for the occurrence of a busy channel is equal to $P_t^{(k+n)}$ since all CVs are assumed to behave the same. As a result, CV $0$ goes from state $(k,n)$ to state $(k,n-1)$ with probability $1-P_t^{(k+n)}$. In contrast, when a transmission occurs, the HPCV will be incremented to $k+1$ and the number of waiting time slots is given by the difference of the HPCV and the ID of CVs. As a result, CV $0$ goes from state $(k,n)$ to state $(k+1,N-(k+1))$ with probability  $P_t^{(k+n)}$.

To characterize $P_t^{(k)}$, we note that CV $0$ has a BSM to transmit at state $(k,0)$ when the average delay from its last turn of transmission, which we denote by $T^{(k)}$, exceeds the inter arrival time of BSMs $T_{\rm B}$. In particular we have
\begin{equation}\label{eq:tx_prob}
P_t^{(k)} = \min \{ \frac{T^{(k)}}{T_{\rm B}} , 1\}.
\end{equation}

\begin{figure}[t]
	\centering
	\includegraphics[width=9cm]{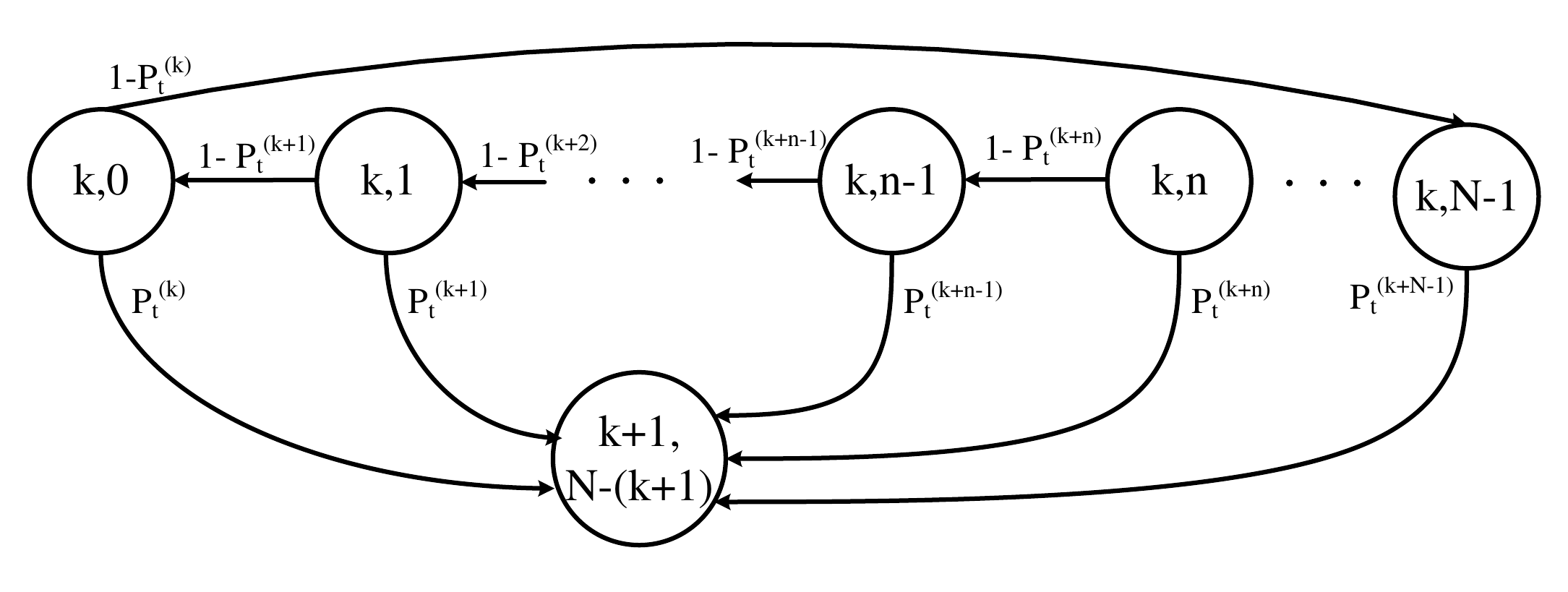}
	\caption{Different possibilities of reaching state $(k+1,N-(k+1))$.}
	\label{fig:path}
\end{figure}

To calculate $T^{(k)}$, we note that the last turn of transmission may occur at any state $(k-j,0)$ where $0\le j \le k$. Therefore, we need to calculate the average delay of going from state $(k-j,0)$ to state $(k,0)$ while not passing any other state $(r,0)$, where $k-j \le r < k$. In doing so, we first calculate the average delay of going from state $(k,n)$ to state $(k',0)$, where $k' \ge k$. CV $0$ needs to traverse the following path between states:
\begin{multline*}
(k,n) \rightarrow (k+1,N-(k+1)) \rightarrow\\
 (k+2,N-(k+2)) \rightarrow \cdots \rightarrow (k',N-k') \rightarrow (k',0).
\end{multline*}
We define $T_{k,n,k'}$ and $P_{k,n,k'}$ as the average delay and the probability of going from state $(k,n)$ to state $(k',0)$, respectively. Calculating $T_{k,n,k'}$ and $P_{k,n,k'}$ requires calcultaing the delay and the probability of the sub-sections of the path between $(k,n)$ to state $(k',0)$ through a set of lemmas given below.
\begin{lmm}
The probability of going from state $(k,n)$ to state $(k+1,N-(k+1))$ while not passing state $(k,0)$ is
\begin{multline}\label{path_rho1}
\rho^{(1)}(k,n) =\\
 P_t^{(k+n)} + \sum_{l=1}^{n-1} P_t^{(k+n-l)} \left(\prod_{m=1}^{l}\left(1-P_t^{(k+n-m+1)}\right) \right).
\end{multline}
\end{lmm}
\begin{proof}
Referring to Fig. \ref{fig:path}, there are $n-1$ possible paths between state $(k,n)$ and state $(k+1,N-(k+1))$. The first one is straightly going from $(k,n)$ to $(k+1,N-(k+1))$. The second is to experience an idle channel and going from $(k,n-1)$ to $(k+1,N-(k+1))$. The $(n-1)^{\rm th}$ path is to experience $n-1$ idle channels and going from $(k,1)$ to $(k+1,N-(k+1))$. The probability of going from $(k,n)$ to $(k+1,N-(k+1))$ is the summation of the probabilities of $n-1$ paths because all represent mutually exclusive events. For the path with $l$ idle channels, we note that CV $0$ goes from $(k,n)$ to $(k,n-l)$ with the probability $\prod_{m=1}^{l}\left(1-P_t^{(k+n-m+1)}\right)$, and then goes from $(k,n-l)$ to $(k+1,N-(k+1))$ with the probability $P_t^{(k+n-l)}$. As a result, the probability of traversing the path with $l$ idle channels is
\begin{equation}\label{eq:path2}
P_t^{(k+n-l)} \left(\prod_{m=1}^{l}\left(1-P_t^{(k+n-m+1)}\right) \right).
\end{equation}
 Note that the probability of the channel with zero idle channels is  $P_t^{(k+n)}$. Summation of the probabilities of all paths gives \eqref{path_rho1}.
\end{proof}
\begin{lmm}
The average time of going from state $(k,n)$ to state $(k+1,N-(k+1))$ while not passing state $(k,0)$ is
\begin{multline}\label{path_tau1}
\tau(k,n) =\frac{1}{\rho^{(1)}(k,n)}\times\Bigg (P_t^{(k+n)}T_D +\\
 \sum_{l=1}^{n-1} P_t^{(k+n-l)} \left(\prod_{m=1}^{l}\left(1-P_t^{(k+n-m+1)}\right) \right)\left(l T_s + T_D\right)\Bigg),
\end{multline}
where $T_D$ is the duration of a BSM transmission and $T_s$ is the time slot duration.
\end{lmm}
\begin{proof}
The delay of the path with $l$ idle channels is equal to $lT_s + T_D$, and the associated probability is given by \eqref{eq:path2}. The average delay is obtained by multiplying the probability of each path by the associated delay, resulting in \eqref{path_tau1}. Note that the result is divided by $\rho^{(1)}(k,n)$ becuase the delay should be calculated given that CV $0$ goes from $(k,n)$ to $(k+1,N-(k+1))$.
\end{proof}
\begin{lmm}
The probability of going from state $(k,n)$ to state (k,0) is
\begin{equation}\label{eq:path3}
\rho^{(2)}(k,n) = \prod_{m=0}^{n-1}\left(1-P_t^{(k+n-m)}\right)
\end{equation}
\begin{proof}
As shown in Fig. \ref{fig:path}, CV 0 goes from $(k,n)$ to $(k,n-1)$ when the channel is idle in all intermediate states. Therefore, the probability of the path is the product of the probabilities of all intermediate idle channels, as in \eqref{eq:path3}.
\end{proof}
\end{lmm}
Using \textbf{Lemmas 1 to 3}, we now obtain the delay of going from state $(k,n)$ to state $(k',0)$ as
\begin{align}\label{eq:path_delay}
	&T_{k,n,k'} =\\\nonumber&
		\begin{cases}
			NT_s, \quad k' = k, \quad n= 0\\
			nT_s, \quad k' = k, \quad n> 0\\
			\tau(k,n) + \sum_{l=1}^{k'-k-1} \tau(k+l , N-(k+l)) + (N-k')T_s,\\
			 \quad k'\ge k+1\\
		\end{cases}
\end{align}
where $k\in [0,N-1]$, $k'\in [0,N]$; and $k' = N$ happens when HPCV increases from $0$ to $N-1$ and goes back to $0$ while CV $0$ does not pass any transmission state.
The probability of going from state $(k,n)$ to state $(k',0)$ is
\begin{align}\label{eq:path_prob}
	&P_{k,n,k'} =&
		\begin{cases}
			\rho^{(2)}(k,n), \quad  k'=k, \forall n\\
			\rho^{(1)}(k,n) \times \prod_{l=1}^{k'-k-1} \rho^{(1)}(k+l , N-(k+l))\times\\
			  \rho^{(2)}(k',N-k'), \quad k'\ge k+1, k'\le N-1\\
			\rho^{(1)}(k,n) \times \prod_{l=1}^{k'-k-1} \rho^{(1)}(k+l , N-(k+l)),\\
			 \quad k'\ge k+1, k' = N\\
		\end{cases}
\end{align}
where $k\in [0,N-1]$ and $k'\in [0,N]$.

Having $T_{k,n,k'}$ and $P_{k,n,k'}$ at hand, we obtain the average delay from the last turn of transmission at state $(k,0)$ from
\begin{equation}\label{eq:delay_turn}
T^{(k)} = \frac{1}{\sum_{j=0}^{k}P_{k-j,0,k}b_{k-j,0}}\sum_{j=0}^{k}T_{k-j,0,k}P_{k-j,0,k}b_{k-j,0},
\end{equation}
where $b_{k,n}$ is the probability that CV 0 is at state $(k,n)$.

According to \eqref{eq:delay_turn}, having $T^{(k)}$ requires the values of state probabilities, i.e., $b_{k,n}$. We obtain a system of linear equations in terms of state probabilities from Fig. \ref{fig:markov}. The probability of state $(k,n)$ is
\begin{align}\label{eq:knprob}
	&b_{k,n} =\\\nonumber&
		\begin{cases}
			\left(1 - P_t^{(k+n+1)}\right)b_{k,n+1},  \quad \text{mod}( k+n , N)\neq 0\\
			\left(1 - P_t^{(k+n+1)}\right)b_{k,n+1} + \sum_{m=0}^{N-1}b_{k-1,m}P_t^{(k-1+m)}.\\
\quad \text{mod}( k+n , N) = 0\\
		\end{cases}
\end{align}
To ensure that all state probabilities sum up to one, we add $\sum_{k=0}^{N-1}\sum_{n=0}^{N-1}b_{k,n}=1$ to the system of linear equations in \eqref{eq:knprob}.

The maximum value of MAC delay is the delay between two consecutive turns of transmission, denoted as $\Delta$. Thus, we first obtain $\Delta$ and then we find the MAC delay. The value of $\Delta$ depends on state probabilities and transition probabilities, and it is the expected delay of going from state $(k,0)$ to one of successive transmission states. Note that the CV can only go from state $(k,0)$ to one of $(k+j,0)$ states where $0\le j\le N-k$. The delay and probability of the path between states $(k,0)$ and $(k+j,0)$ are given by \eqref{eq:path_delay} and \eqref{eq:path_prob}, respectively. Hence, the delay between two consecutive turns of transmission, given that CV $0$ is at one of transmission states, is
\begin{equation}\label{eq:delta}
\Delta = \frac{1}{\sum_{k=0}^{N-1} b_{k,0}}\sum_{k=0}^{N-1} b_{k,0} \sum_{j=0}^{N-k}T_{k,0,k+j}P_{k,0,k+j}.
\end{equation}

Some CVs may fail to successfully decode a transmitted BSM due to poor channel conditions. Therefore, it is necessary to obtain the average delay between a series of transmissions that concludes with a successful BSM delivery. We note that $\Delta$ in\eqref{eq:delta} is the delay between two consecutive transmissions grants. Assuming a packet loss probability \(P_e\), the probability of a successful transmission is \((1 - P_e)\). Consequently, the average delay between consecutive transmissions without any unsuccessful transmissions is \((1 - P_e)\Delta\). By the same reasoning, the average delay for a series of \(n\) consecutive transmissions, consisting of \(n-1\) unsuccessful transmissions followed by a successful transmission, is \(n\Delta (1 - P_e)P_e^{n-1}\). Therefore, the average delay over all possible series of transmissions is
\begin{equation}\label{eq:avgdelta}
\widetilde{\Delta} = \sum_{n=1}^{\infty}n\Delta (1-P_e)P_e^{n-1} = \frac{\Delta}{1-P_e}.
\end{equation}

The average MAC delay depends on the value of $\widetilde{\Delta}$ with respect to $T_B$. Suppose that $\widetilde{\Delta}$ is greater than $T_B$, therefore, a new BSM will arrive, on average, $T_B/2$ seconds after the first turn of transmission. Therefore, the MAC delay would  be $\widetilde{\Delta} - T_B/2$. On the contrary, when $\widetilde{\Delta}$ is smaller than $T_B$, a new BSM may arrive at any instant between the first and second turns of transmission. As a result, the average MAC would be $\widetilde{\Delta}/2$. Therefore, the average MAC delay is
\begin{align}\label{eq:mac_delay}
	&\tau_{\rm MAC} =&
		\begin{cases}
			\widetilde{\Delta} - T_B/2, \quad \widetilde{\Delta} \ge T_B\\
			\widetilde{\Delta}/2, \quad \widetilde{\Delta} < T_B.\\
		\end{cases}
\end{align}


According to \eqref{eq:delta} and \eqref{eq:mac_delay}, obtaining $\tau_{\rm MAC}$ requires $b_{k,n}$, $T_{k,n,k+j}$, and $P_{k,n,k+j}$ which are highly cross-coupled. Therefore, we adopt an iterative approach to find $\tau_{\rm MAC}$. In doing so, we begin by a random initialization of $P_t^{(k)}$, followed by a while loop whose $t^{\rm th}$ iteration includes solving the linear equation system of \eqref{eq:knprob}, updating $T^{(k)}$ from \eqref{eq:delay_turn}, updating $P_t^{(k)}$ from \eqref{eq:tx_prob}, and calculating $\tau_{\rm MAC}^{(t)}$ according to \eqref{eq:mac_delay}. This procedure is repeated until a change in two successive values of $\tau_{\rm MAC}$ is smaller than a threshold or the total number of iterations exceeds a certain value $G$. Algorithm \ref{alg:mac} summarizes the iterative approach. 

\begin{algorithm}
	\DontPrintSemicolon
	{\bf Initialize:} $P_t^{(k)}$ by random values.\\
	$\tau_{\rm MAC}^{(0)} = M$ (very large)\\
	$t = 0$\\
	\Repeat{$|\tau_{\rm MAC}^{(t)} - \tau_{\rm MAC}^{(t-1)}| \le \varepsilon$ or $t\ge G$}
	{			
		$t=t+1$\\
		Compute $b_{k,n}$ by solving the linear equation in \eqref{eq:knprob}\\
		Update $T^{(k)}$ from \eqref{eq:delay_turn}\\
		Update $P_t^{(k)}$ from \eqref{eq:tx_prob}\\
		Compute $\tau_{\rm MAC}^{(t)}$ from \eqref{eq:mac_delay}
	}
	\caption{Computing MAC delay}
	\label{alg:mac}
\end{algorithm}

To gain a better understanding of the collision-free scheme's performance limits, we evaluate the average MAC delay in two extreme cases: high traffic regime, i.e., when $T_B$ is very small, and low traffic regime, i.e., when $T_B$ is very large.
\subsection{High traffic regime}\label{high_traffic}
When $T_B$ is very small, each eligible CV has a BSM for transmission, that is, $P_t^{(k)} \approx 1, \forall k$. Therefore, each eligible CV occupies the channel for $T_D$ seconds. As a result and referring to Fig. \ref{fig:markov}, the state of CV 0 is always changing between different rows of the Markov state model. In other words, CV 0 can only be at one of $(k,N-k)$ states, which means that CV 0 is only eligible for transmission at state $(0,0)$. Therefore, the value of $\Delta$ is the delay of the path from state $(0,0)$ to state $(0,0)$ that includes only $(k,N-k)$ states. This path includes $N$ states and the delay between two consecutive states is $T_D$. Hence, the value of $\Delta$ is $N T_D$ seconds. Besides, since in high traffic regime $T_B$ is very small, it is very likely for $\widetilde{\Delta}$ to be greater than $T_B$. As a result, the worst-case average MAC delay of collision-free scheme is $N T_D - T_B/2$ according to \eqref{eq:mac_delay}.
\subsection{Low traffic regime}\label{low_traffic}
When $T_B$ is very large, eligible CVs are not likely to have a BSM for transmission, that is $P_t^{(k)} \approx 0, \forall k$. Therefore, eligible CVs do not occupy the channel. As a result and referring to Fig. \ref{fig:markov}, the state of CV 0 is always changing between different states in a single row of the Markov state model. In other words, CV 0 leaves one of $(k,0)$ states and comes back to that state without a change in HPCV. Hence, the value of $\Delta$ is about $NT_s$. Since in low traffic regime $T_B$ is very large, it is very likely for $\widetilde{\Delta}$ to be smaller than $T_B$. As a result, the best-case average MAC delay of collision-free scheme is $N T_s/2$ according to \eqref{eq:mac_delay}.

\section{Implementation Framework}\label{frame_sec}
\subsection{Overview} 
OPNET has been one of the most popular network simulators in the last decade, providing high-fidelity modeling, simulation, and analysis of a broad range of wireless networks. In this section, we describe the implementation framework for deploying the proposed MAC schemes and IEEE 802.11p using OPNET. OPNET does not model IEEE 802.11p by default; therefore, we modify the current 802.11a protocol to comply with IEEE 802.11p, which adopts OFDM and the EDCA of HCF in the physical and MAC layers, respectively. Note that all BSMs have the same priority, so there is no need to use the EDCA function for different traffic types in CVs. Additionally, we apply the CCH switch, as introduced in \cite{sun2011performance}, and consider other differences between IEEE 802.11p and IEEE 802.11a (e.g., working frequency, data rates, and bandwidth).
\begin{figure}[h]
\centering
\includegraphics[width=8cm]{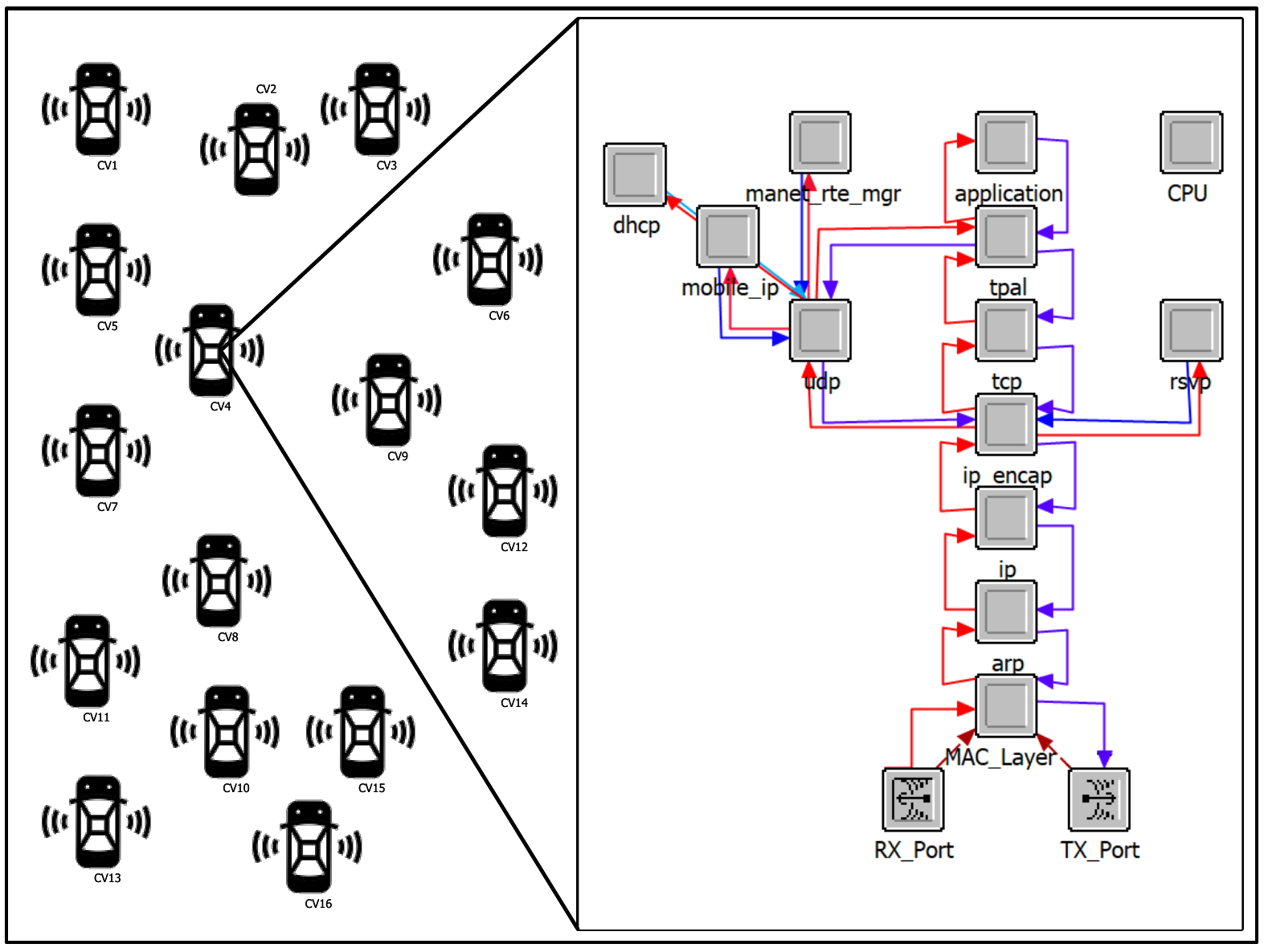}
\caption{Network and node layers model.}
\label{fig:netmodel}
\end{figure}

There are three layer models in OPNET: network layer model, node layer model, and process layer model. In the network layer model, as shown in Fig. \ref{fig:netmodel}, we consider a number of CVs with full mesh connection, meaning that the BSMs transmitted by each CV can be received by all other CVs. The node layer model comprises a set of processors that implement the procedures of sending and receiving messages in each CV, based on the TCP/IP architecture. BSMs are generated in the application layer processor, converted into TCP/UDP packets in the transport layer processors, with IP and address resolution executed in the internet layer, and finally, MAC and physical layer procedures are performed in the network access layer processors.
To implement the proposed scheme, we modify the default WLAN-MAC process model. The IEEE 802.11 process model has various states with several conditional transitions based on CSMA operation and channel status. Since unique IDs are assigned to CVs and transmissions are scheduled in our scheme, the modified process layer model is significantly simplified compared to IEEE 802.11. The proposed model is described in the following subsection.
\begin{figure}[h]
\centering
\includegraphics[width=9cm]{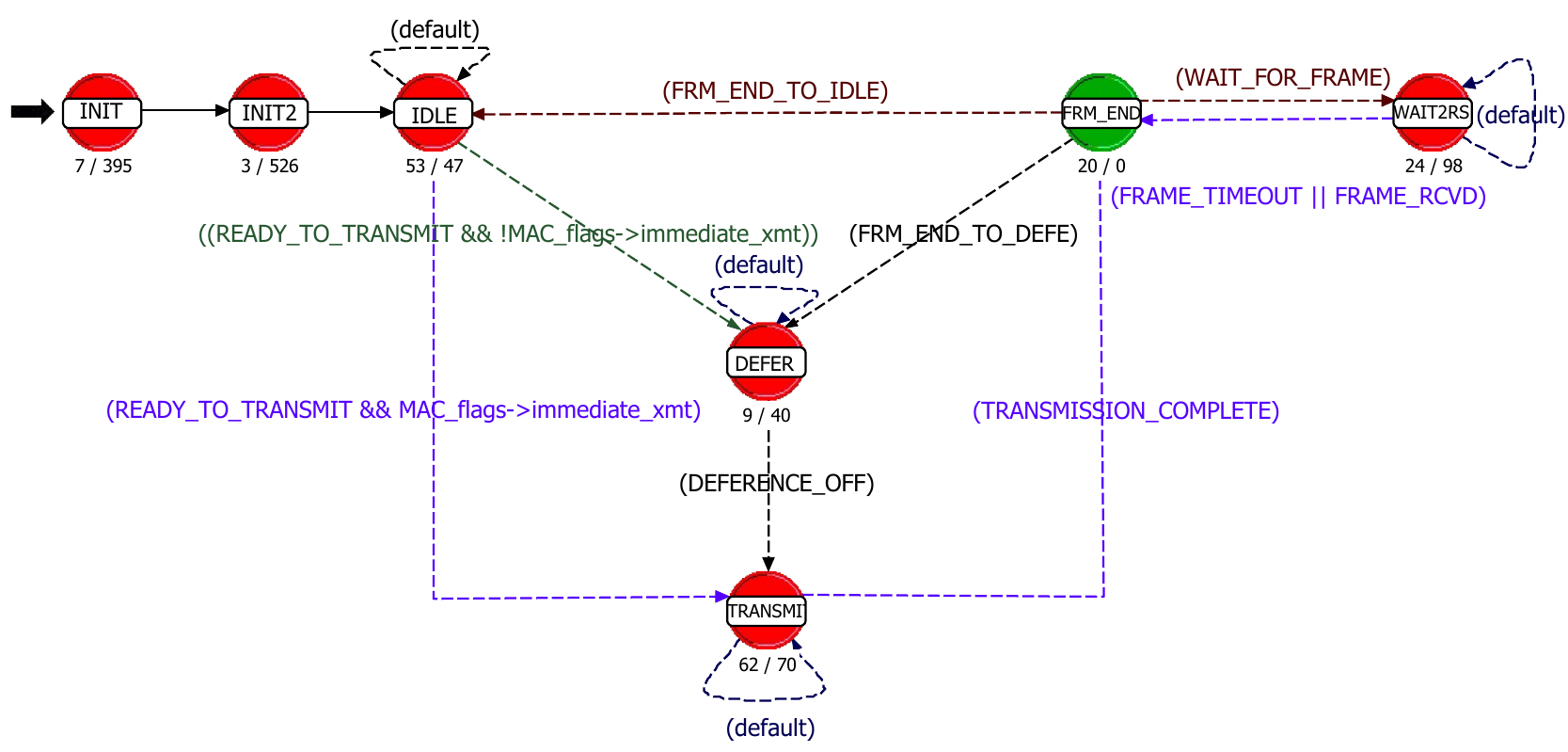}
\caption{Proposed MAC Process model.}
\label{fig:wlanproc}
\end{figure}

\subsection{The Proposed MAC Process Model}
As shown in Fig. \ref{fig:wlanproc}, the MAC states for the proposed scheme are as follows:
\subsubsection{``Init" state}
The process model is initialized in this state, where all attributes are loaded, including reading model attribute values, creating global node lists, and registering statistics handlers. A unique ID is also assigned to each node.
\subsubsection{``Idle" state}
In this state, the process waits until a packet arrives from a higher or lower layer. The following interrupts may occur: 
\\ \tab \tab a. A BSM arrives from the application layer,
\\ \tab \tab b. A DATA frame is received from the physical layer,
\\ \tab \tab c. A status change in the radio (Rx or Tx).
When a BSM arrives from the application layer, the idle state first queues any buffered BSMs, sets a waiting time counter based on node ID, HPCV or a generated random number, current time, and the last data packet received time, and then transitions to the defer state.
\subsubsection{``Defer" state}
The defer state's primary purpose is to wait for the counter to expire while the node continuously listens to the channel. If a data packet is received, the counter is reset based on the new HPCV (or a new random number in the baseline random scheme). When the counter expires with no signal detected, the node transitions to the transmit state. The proposed model, based on a TDMA structure and an HPCV-based priority algorithm, eliminates the need for carrier sensing similar to 802.11p. The CV sets the timer according to the latest HPCV of the network, and if a new packet is received while waiting, the previous timer is canceled and reset.
\subsubsection{``Transmit" state} 
In this state, the node sends all queued BSMs and updates the HPCV field. Note that when evaluating the AoI, only one BSM is transmitted and all other buffered BSMs are removed.
\subsubsection{``Frame end" state}
The primary purpose of this state is to ensure that the buffer is empty and all data is correctly sent to the physical layer. Here, the system checks for any pending transmissions and waits for a predetermined period to confirm successful transmission. This procedure is summarized in Algorithm 2.

\begin{algorithm}
	\emph{Initialize MAC variables and set the waiting time parameters (e.g. MAC scheme, ID, $N$, HPCV, and $T_s$)}\;
	\emph{Waiting for packet arrival in idle state}\;
	\eIf{Packet arrived from PHY and packet type is data}{
		\emph{Update HPCV}\;
		\If{Packet destination = Node ID}{\emph{Send packet to the higher layer}\;}}
	(\textbf{if} Packet arrived from application layer \textbf{then})
	{\emph{Schedule the counter (based on HPCV, ID, current time and last data transmission time)}\;
		\emph{Go to defer state}}
	\While {(Counter $-$ Current time) $>$ 0}{\emph{Listen to the channel and reschedule if any data type packet received from PHY}}
	\If{(Counter $-$ Current time) = 0}{\emph{Go to transmit state}\;}
	\emph{Transmit data with updated HPCV}\;
	\emph{Go to idle state}\;
	\caption{MAC layer process}
\end{algorithm}

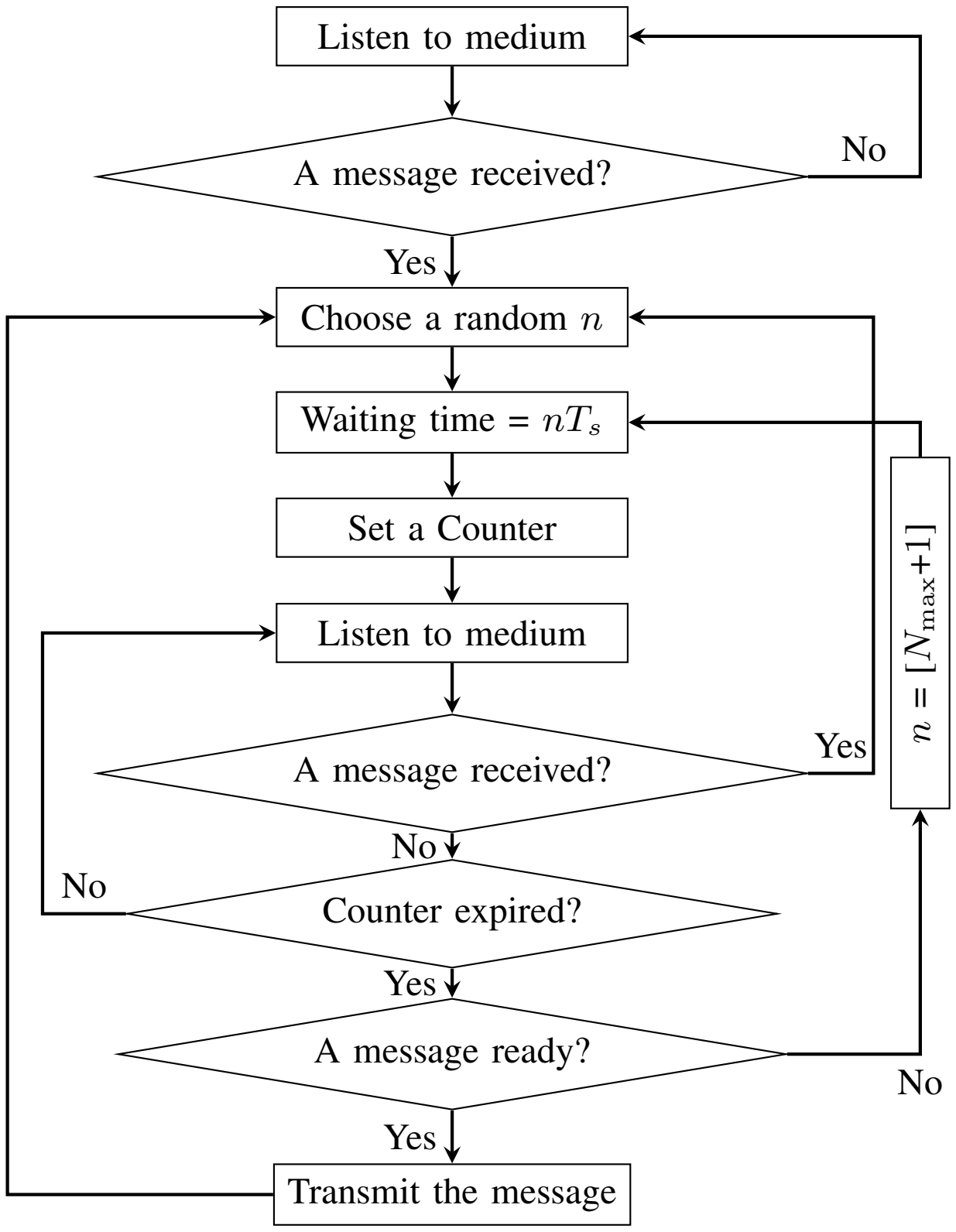
\begin{figure}[!h]
	\centering

\begin{tikzpicture}[node distance=1.2cm,font=\small]
	\node (start) [process] {Listen to medium};
	\node (dec1) [decision, aspect=6, below of=start] {A message received?};
	\node (rect1) [process, below of=dec1] {Choose a random $n$};
	\node (rect2) [process, below of=rect1,node distance=0.9cm] {Waiting time = $nT_s$};
	\node (rect3) [process, below of=rect2,node distance=0.9cm] {Set a Counter};
	\node (rect4) [process, below of=rect3,node distance=0.9cm] {Listen to medium};
	\node (dec2) [decision, aspect=6, below of=rect4] {A message received?};
	\node (dec3) [decision, aspect=6, below of=dec2] {Counter expired?};
	\node (dec4) [decision, aspect=6, below of=dec3] {A message ready?};
	\node (rect5) [process, right of=rect4,node distance=4cm,text width=2cm,rotate=90] {$n$ = [$N_{\rm max}$+$1$]};
	\node (rect6) [process, below of=dec4] {Transmit the message};

	\draw [arrow] (start) -- (dec1);
	\draw [arrow] (dec1) -- node[anchor=east] {Yes} (rect1);
	\draw [arrow] (dec1) -- node[anchor=south] {No} + (4,0) |- (start);
	\draw [arrow] (rect1) -- (rect2);
	\draw [arrow] (rect2) -- (rect3);
	\draw [arrow] (rect3) -- (rect4);
	\draw [arrow] (rect4) -- (dec2);
	\draw [arrow] (dec2) -- node[anchor=east] {No} (dec3);
	\draw [arrow] (dec3) -- node[anchor=east] {Yes} (dec4);
	\draw [arrow] (dec4) -- node[anchor=east] {Yes} (rect6);
	\draw [arrow] (rect6)  -- + (-3.8,0) |- (rect1);
	\draw [arrow] (rect5) |- (rect2);
	\draw [arrow] (dec2) -- node[anchor=south] {Yes} + (3.6,0) |- (rect1);
	\draw [arrow] (dec3) -- node[anchor=south] {No} + (-3.5,0) |- (rect4);
	\draw [arrow] (dec4) -| node[anchor=north] {No} (rect5);
\end{tikzpicture}

\caption{The Random MAC Scheme Flowchart.}
\label{fig:Random}
\end{figure}

\section{Performance Evaluation}\label{eval_sec}
In this section, we evaluate the performance of the collision-free scheme by OPNET. We consider two baseline schemes for  comparison. The first one is IEEE 802.11p, which is a natural choice for baseline scenario. We have also developed
a second baseline, referred to as the random MAC scheme, for a more comprehensive performance comparison. \textcolor{black}{Compared to IEEE 802.11p, the CW size is fixed and depends on the number of vehicles in the network.} 

\subsection{The Baseline Random MAC Scheme}
As illustrated in Fig. \ref{fig:Random} in the random scheme, the CV $v_n$  chooses a random number $n$ between $0$ and $N_{\rm max}$, and sets its counter according to the chosen number. The random number determines the number of time slots that a CV should wait after the end of transmission time instant. Meanwhile, CV $v_n$ listens to the channel until its counter reaches zero and if no transmission occurs, $v_n$ is eligible for transmission. Note that the transmission of two or more CVs may collide because they may select the same random values. The value of $N_{\rm max}$ is a design parameter that should be experimentally optimized according to the number of CVs ($N$) in the network.
The value of $N_{\rm max}$ impacts the performance of the random MAC scheme. Specifically, lower values of $N_{\rm max}$ result in higher collision rate, while the higher values of $N_{\rm max}$ result in higher wasted time slots and MAC delay. 
According to our simulations, the best value of $N_{\rm max}$ is found to be about $\frac{3N}{4}$, which we use in the subsequent evaluations.
\textcolor{black}{\subsection{Simulation Setup}
Here, we evaluate all the MAC schemes under broadcast transmission of BSMs, where each CV transmits its BSM, and receiving CVs do not return ACKs to the transmitter. The simulation setup is shown in Table \ref{table: simulation parameters},  where two scenarios are considered. The first scenario is suitable for applications that need the successful transmission of all generated packets, such as file transfer protocol (FTP) applications. In this scenario, the buffer size is assumed to be infinite, and each generated packet is queued after all previously generated packets. In the second scenario, which is suitable for BSM delivery, the buffer size is equal to one BSM, and only the last generated BSM is buffered for transmission. We note that low traffic regimes correspond to high values of the BSM generation inter-arrival time $T_B$ while lower values of $T_B$ represent high traffic regimes. Each BSM is assumed to be of two KB data size. A channel code of fixed rate $3/4$ is applied to raw BSMs, and then they are modulated and transmitted with the basic rate of $24$ Mbps. The duration of time slots is assumed to be the same for all three schemes and equal to the standard duration of IEEE 802.11p, which is $13 \, \mu s$.}

 \begin{figure}[b]
	\centering
	\includegraphics[width=8cm]{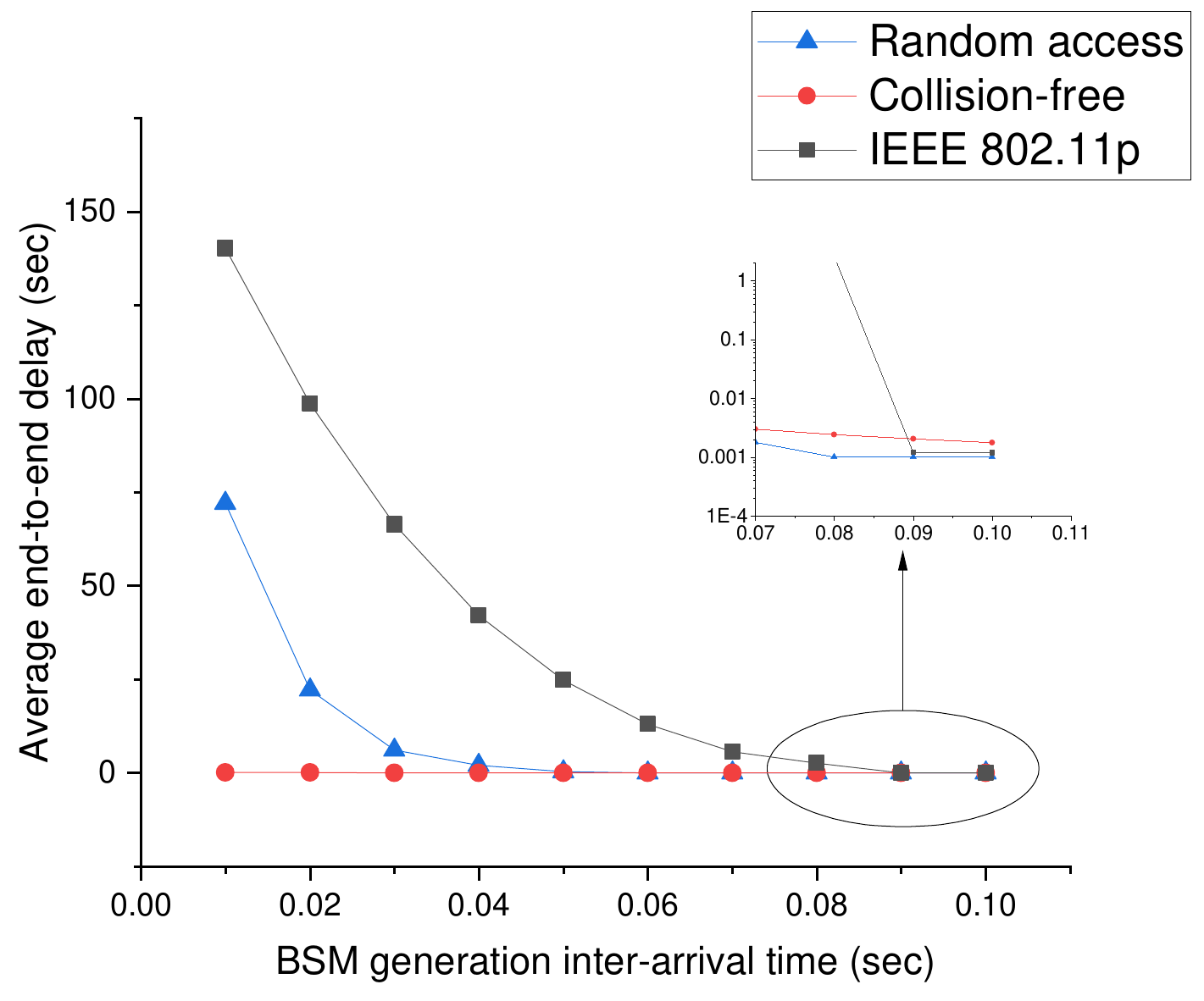}
	\caption{Average E2E delay versus BSM generation inter-arrival time for first scenario.}
	\label{fig:res1}
\end{figure}

\subsection{Simulation Results}
The average E2E delay is shown in  Fig. \ref{fig:res1} for the first scenario, wherein pending BSMs are not dropped and a new BSM is queued after all pending BSMs. \textcolor{black}{For small values of BSM generation inter-arrival time $T_B$, IEEE 802.11p and the random MAC scheme are not able to send the arrived BSMs before the arrival of new BSMs due to random waiting times and collisions. As a result, new BSMs are accumulated at the end of long queues of BSMs, which require an excessive amount of time to be eligible for transmission. Therefore, the E2E delay of IEEE 802.11p and the random MAC scheme are extremely high for small values of $T_B$. On the contrary, the collision-free scheme transmits consecutive BSMs in certain time intervals, resulting in shorter queues of BSMs and much lower E2E delays. As a result, the collision-free scheme succeeds in managing FTP-like applications, while the random scheme and IEEE 802.11p fail to do so.}
\textcolor{black}{For larger values of $T_B$, the queues would be much shorter in all schemes and the average delay of IEEE 802.11p and the random MAC scheme are closer to the the proposed scheme (with IEEE still inferior to the random scheme).}

\begin{table}[t]
	\caption{Simulation Setup}
	\begin{tabularx}{\columnwidth}{|X|X|X|X}
		\hline
		Key                 & First scenario & Second scenario     \\
		\hline
		Simulation duration & 1 Hour & 1 Hour \\
		Number of stations (NS) & 50    & 50    \\
		Size of BSM packets & 2048 Bytes & 2048 Bytes \\
		Start time & uniform(0,5) & uniform(0,5)\\
		Data generation inter-arrival ($T_{\rm B}$) & [0.01, 0.02, ..., 0.1] sec& [0.01, 0.02, ..., 0.1] sec \\
		Modulation & 64-QAM & 64-QAM\\
		Code rate & 3/4 & 3/4\\
		Data rate & 24 Mbps & 24 Mbp \\
		Buffer size & infinite  &  2048 Bytes\\
		Time Slot ($T_{\rm s}$)&$13\mu s$ &$13\mu s$ \\
		IMS1 & $5 \mu s$ & $5 \mu s$\\
		IMS2 & $2 \mu s$ & $2 \mu s$\\
		\hline
	\end{tabularx}
	\label{table: simulation parameters}
\end{table}

\begin{figure}[h]
	\centering
	\includegraphics[width=8cm]{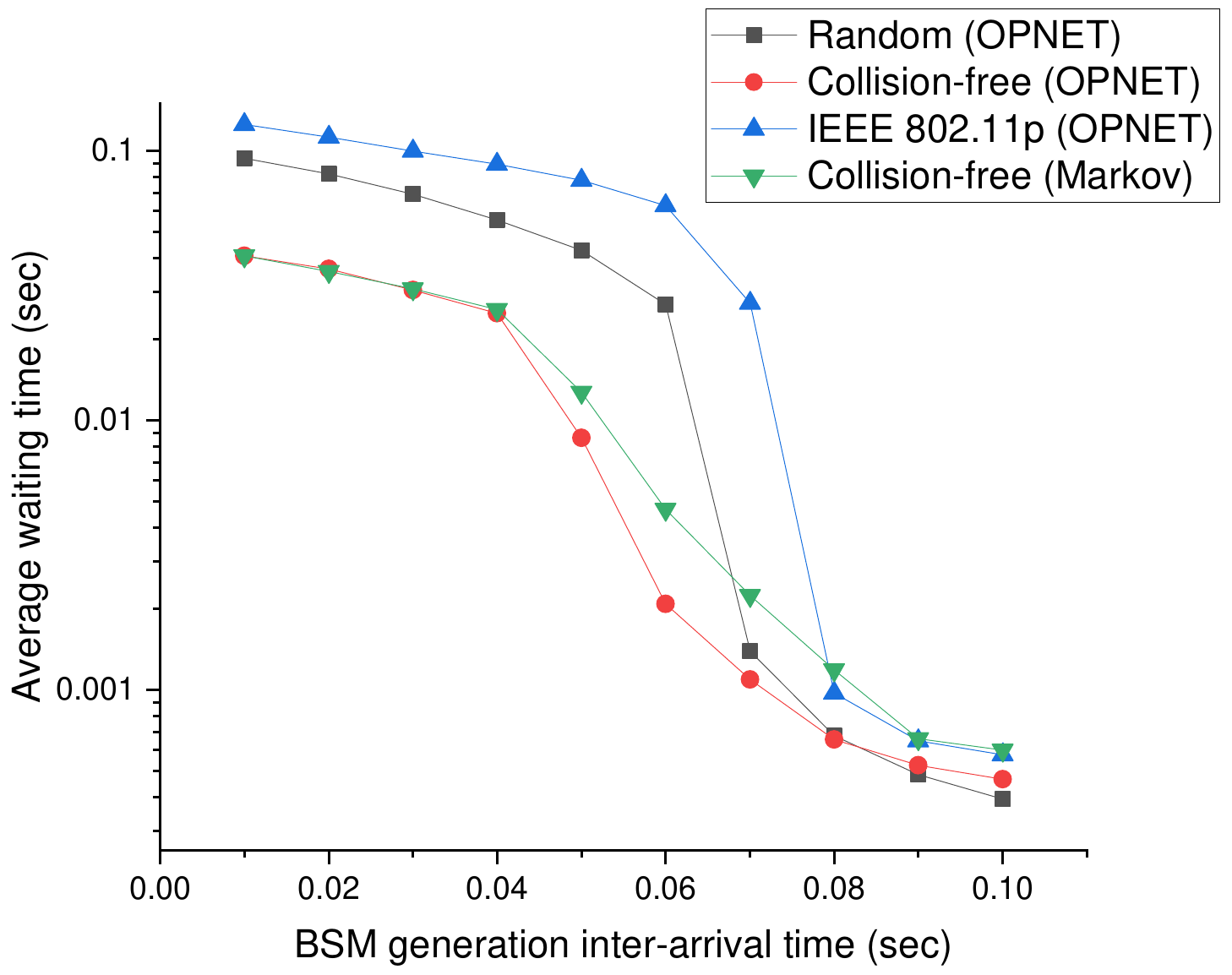}
	\caption{\textcolor{black}{Average waiting time versus BSM generation inter-arrival time for the second scenario.}}
	\label{fig:waiting}
\end{figure}
\textcolor{black}{The first scenario tries to send all the queued BSMs, even when they are outdated by a large amount of time. However, transfer of BSMs with age more than a certain threshold is not reasonable in VANETs because all BSMs contain the same type of information about the vehicles and only the last generated BSM is worthy of transmission.}
As such, we focus 
on the second scenario where the buffer capacity is equal to only one BSM packet size (16384 bits). Besides, the buffer input/output mechanism is changed from the normal mode (dropping the incoming packet if the buffer is full) to a mechanism wherein the old BSM is always replaced with the new one. As a result, always the last generated BSM is pending for transmission. \textcolor{black}{For this scenario, we first investigate the waiting time, i.e., the difference of time instants between the generation of the first BSM after a channel grant and the transmission of the last BSM before a subsequent channel grant. For example, the delay is equal to $t_4 - t_1$ in Fig. \ref{fig:mac_idle}.}

As shown in Fig. \ref{fig:waiting}, the waiting time of all schemes decreases with increase in $T_B$, that is, wiating time decreases as traffic decreases. Besides, the waiting time of the collision-free scheme is lower than those of the random scheme and IEEE 802.11p, especially in the high traffic regime, i.e., for small $T_B$ values. We also note that the minimum and maximum waiting time of the collision-free scheme are compliant with the expressions for low and high traffic regimes in subsections \ref{low_traffic} and \ref{high_traffic}, respectively.
\begin{figure}[t]
	\centering
	\includegraphics[width=8cm]{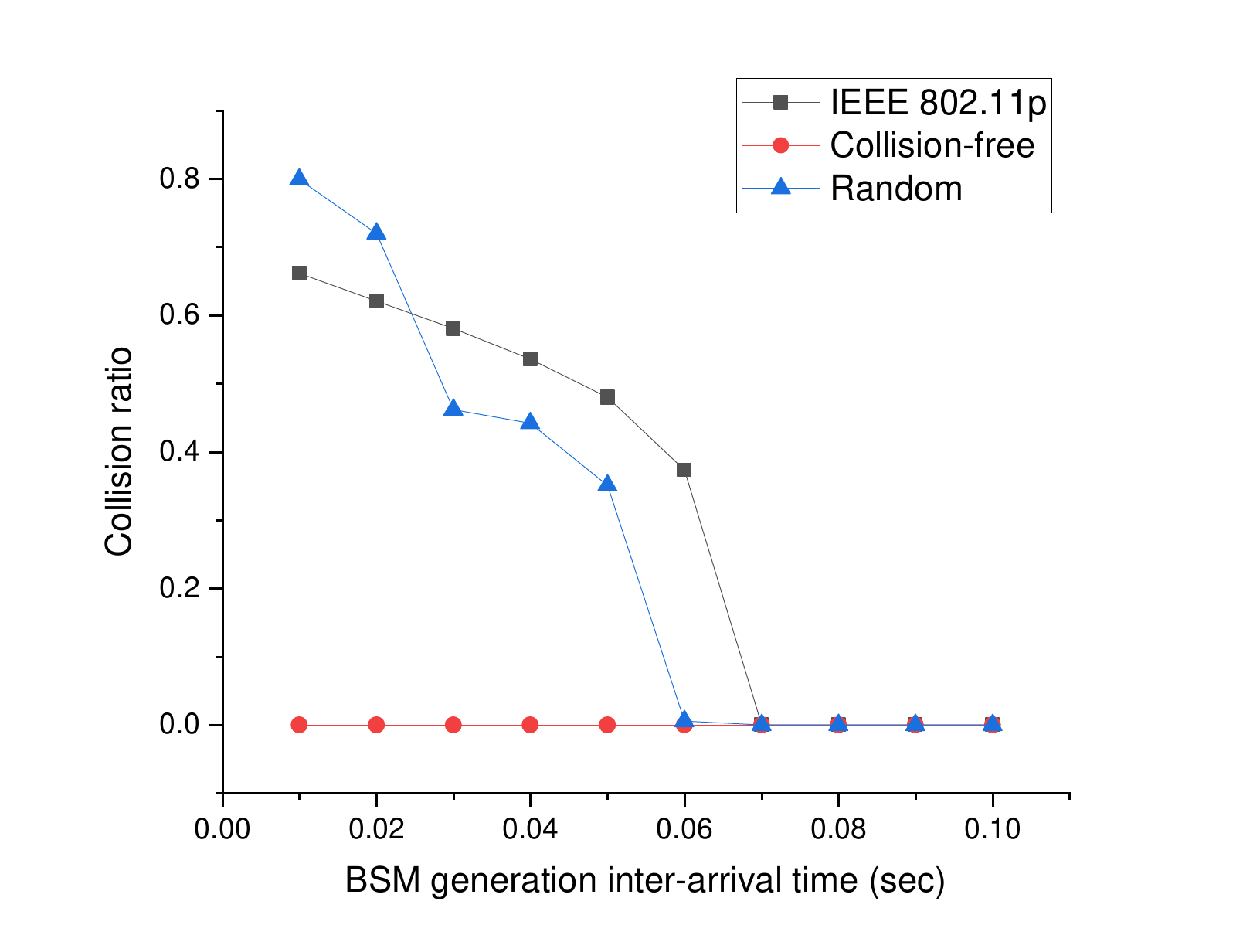}
	\caption{Collision ratio 
		for the proposed and baseline schemes.}
	\label{fig:res3}
\end{figure}
%



\textcolor{black}{Fig.\ref{fig:res3} shows the collision ratio of the BSMs that grant access to the channel to all generated BSMs. We observe that the collision ratio of the collision-free scheme is zero for all values of $T_B$. In other words, the collision-free scheme succeeds to correctly deliver all transmitted BSMs to the receiveing CVs. In contrast, the random scheme and IEEE 802.11p are subject to high ratio of collision for small values of $T_B$, i.e., for dense traffic.}

\begin{figure}[h] 
	\centering
	\subfloat[0\% packet drop rate]{%
		\includegraphics[width=0.45\columnwidth]{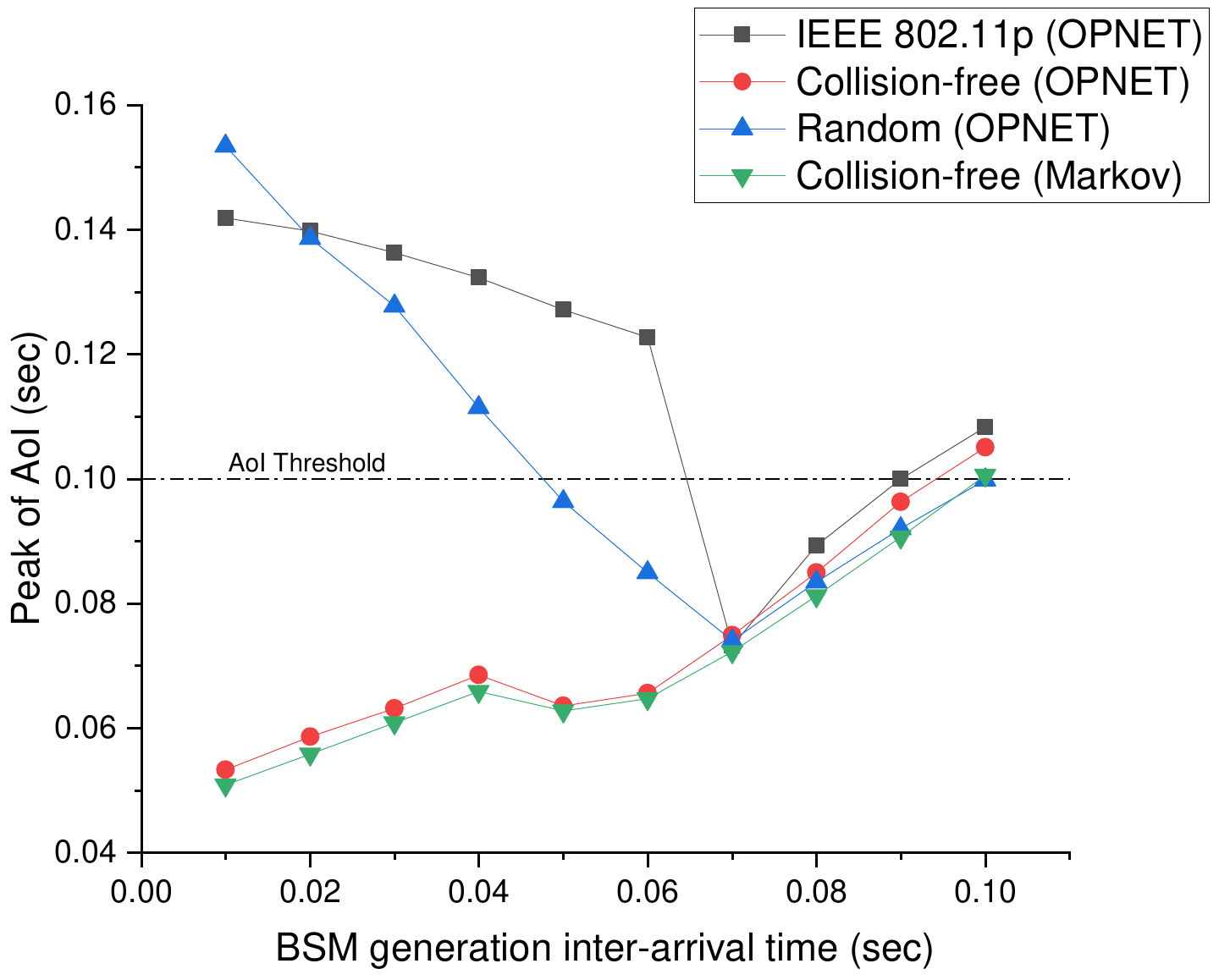}%
		\label{fig:res4a}%
	} \hfill
	\subfloat[2\% packet drop rate]{%
		\includegraphics[width=0.45\columnwidth]{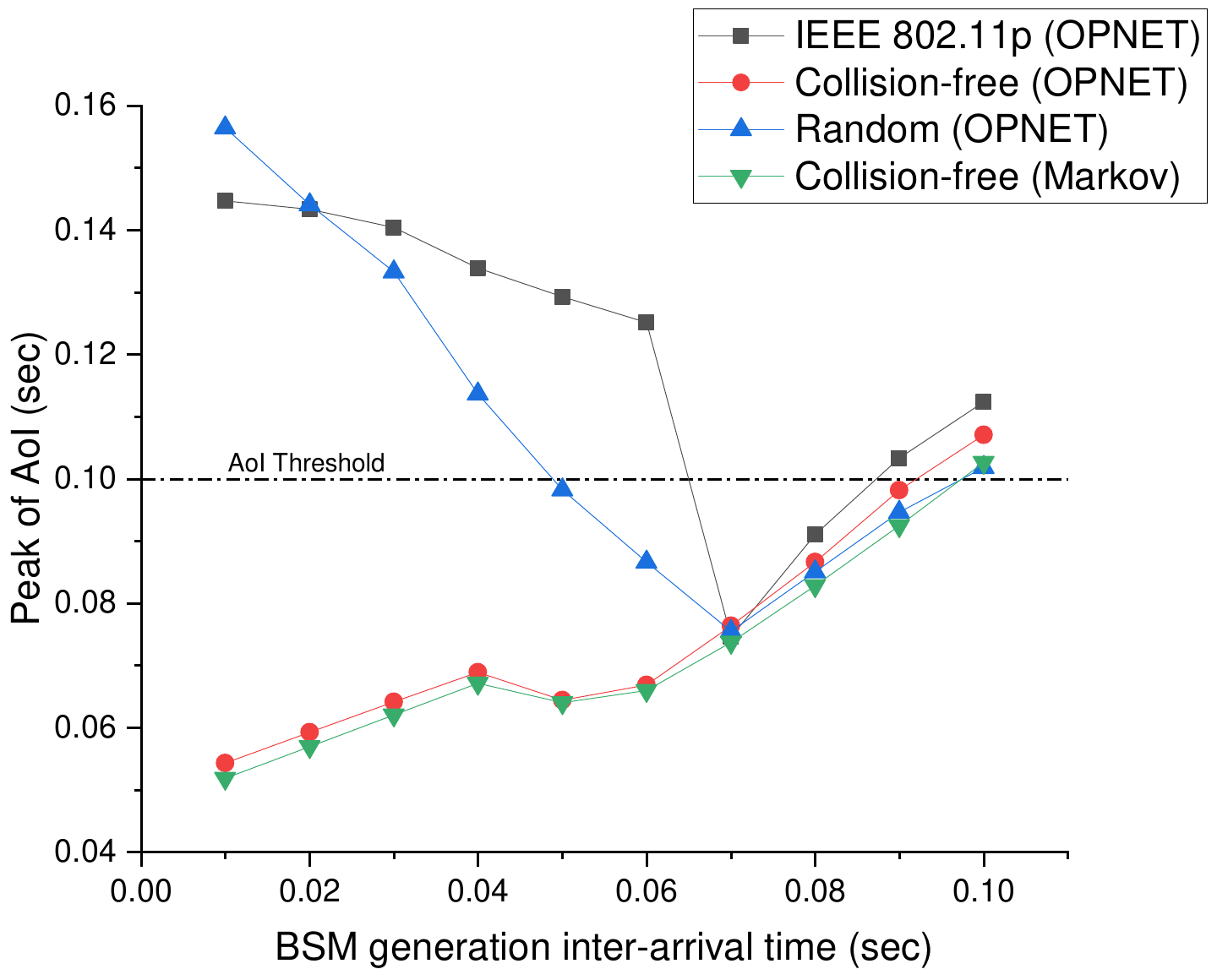}%
		\label{fig:res4b}%
	} \\
	\subfloat[5\% packet drop rate]{%
		\includegraphics[width=0.45\columnwidth]{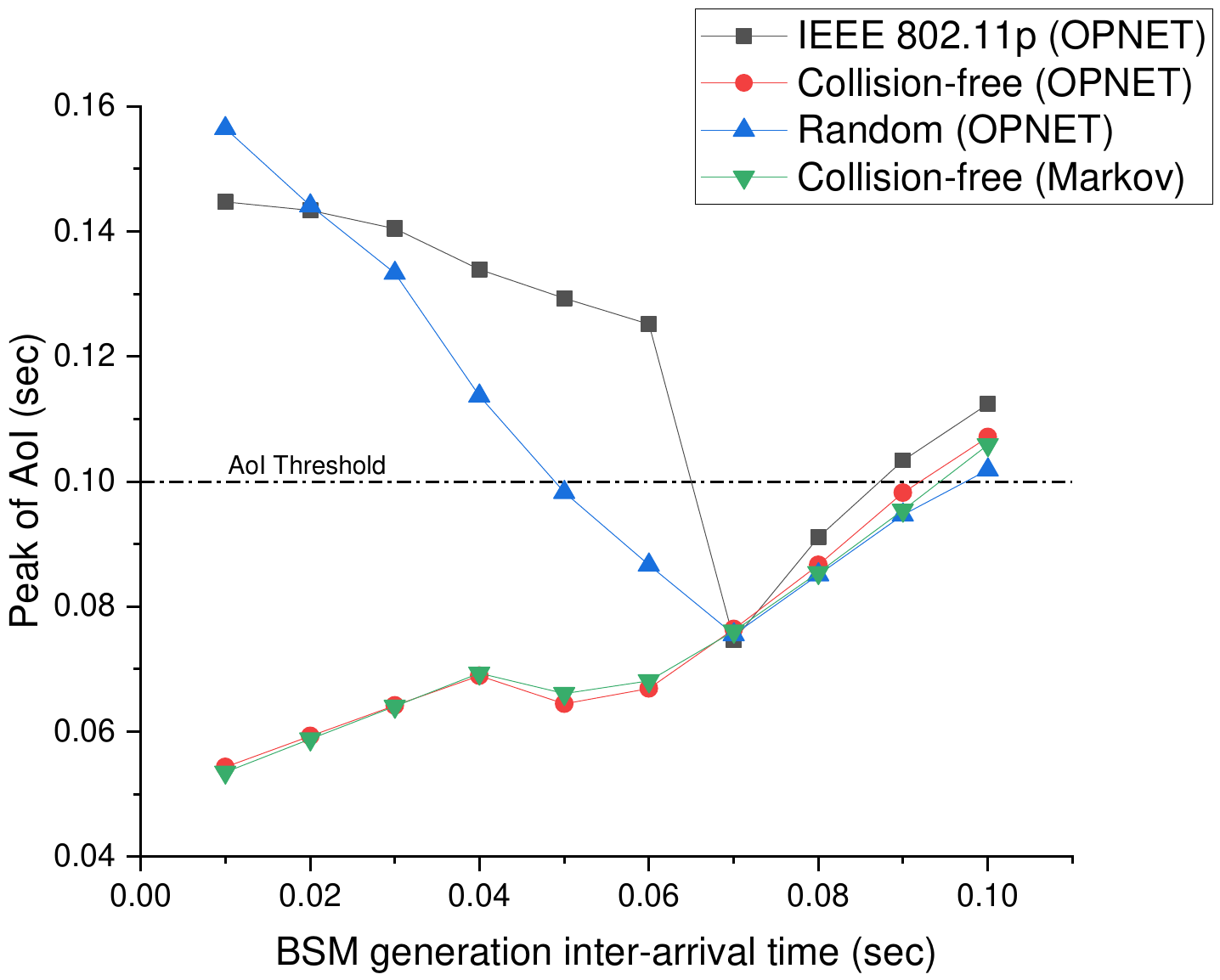}%
		\label{fig:res4c}%
	} \hfill
	\subfloat[10\% packet drop rate]{%
		\includegraphics[width=0.45\columnwidth]{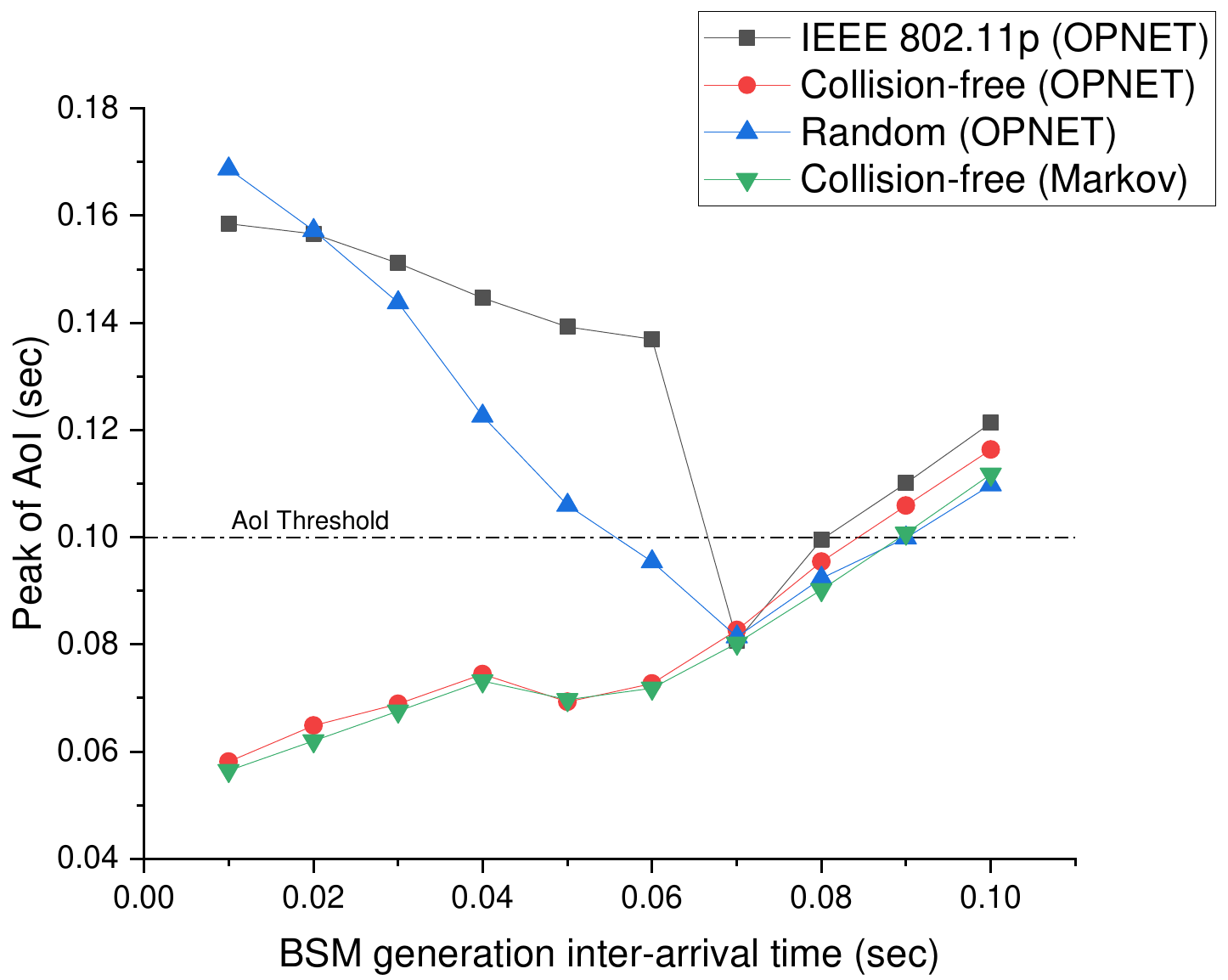}%
		\label{fig:res4d}%
	}
	
	\caption{Peak AoI versus BSM generation inter-arrival time across different channel conditions.}
	\label{fig:res4}
\end{figure}

Fig.\ref{fig:res4} shows the peak AoI of the studied schemes. The AoI is impacted by the correct delivery of BSMs to the receiver. As such, channel imperfections that increase the packet drop rate may incearse AoI as well. To indicate that, we show the peak AoI for different values of packet drop rate in \ref{fig:res4}. It can be observed that the peak AoI increases with larger values of packet drop rate. As a result, the threshold of $100$ ms is met in lower values of $T_B$ for higher values of packet drop rate. Additionally, Since a dedicated time slot is allocated to each CV in the collision-free scheme, there is a possibility of fresher BSM in the buffer at transmission time for smaller values of $T_B$. As a result, the collision-free scheme shows considerably lower AoI for small values of $T_B$ for all packet drop rate values.
In fact, both baseline methods fail to satisfy the peak AoI threshold of 100 ms, which is desired in safety applications \cite{wg2005report} for higher traffic region. For lower traffic regions, all methods perform almost the same. We also note that the obtained peak AoI of the collision-free scheme from Markov model is in almost perfect match with that of the OPNET simulator.
As can also be seen, 
the peak AoI of the random scheme and IEEE 802.11p is decreasing when $T_B\le 0.07$, that is, when they are in full buffer mode.
For larger values of $T_B$, the peak AoI is dominated by the inter arrival time of BSMs, and it increases with $T_B$.



\begin{figure}
	\begin{center}
		\subfloat[Outage definition]{\includegraphics[width=8cm]{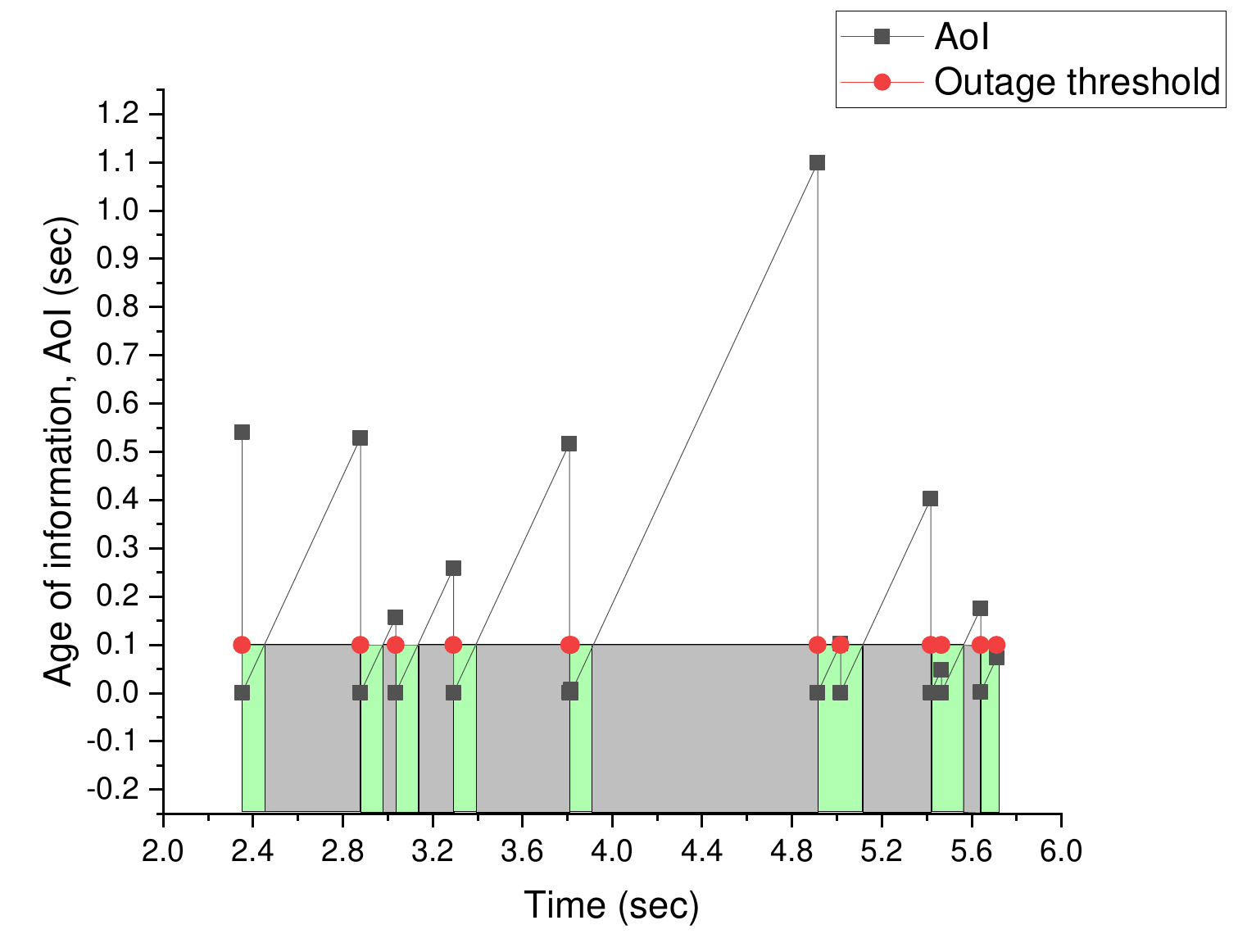}}\qquad
		\subfloat[Outage probability]{\includegraphics[width=8cm]{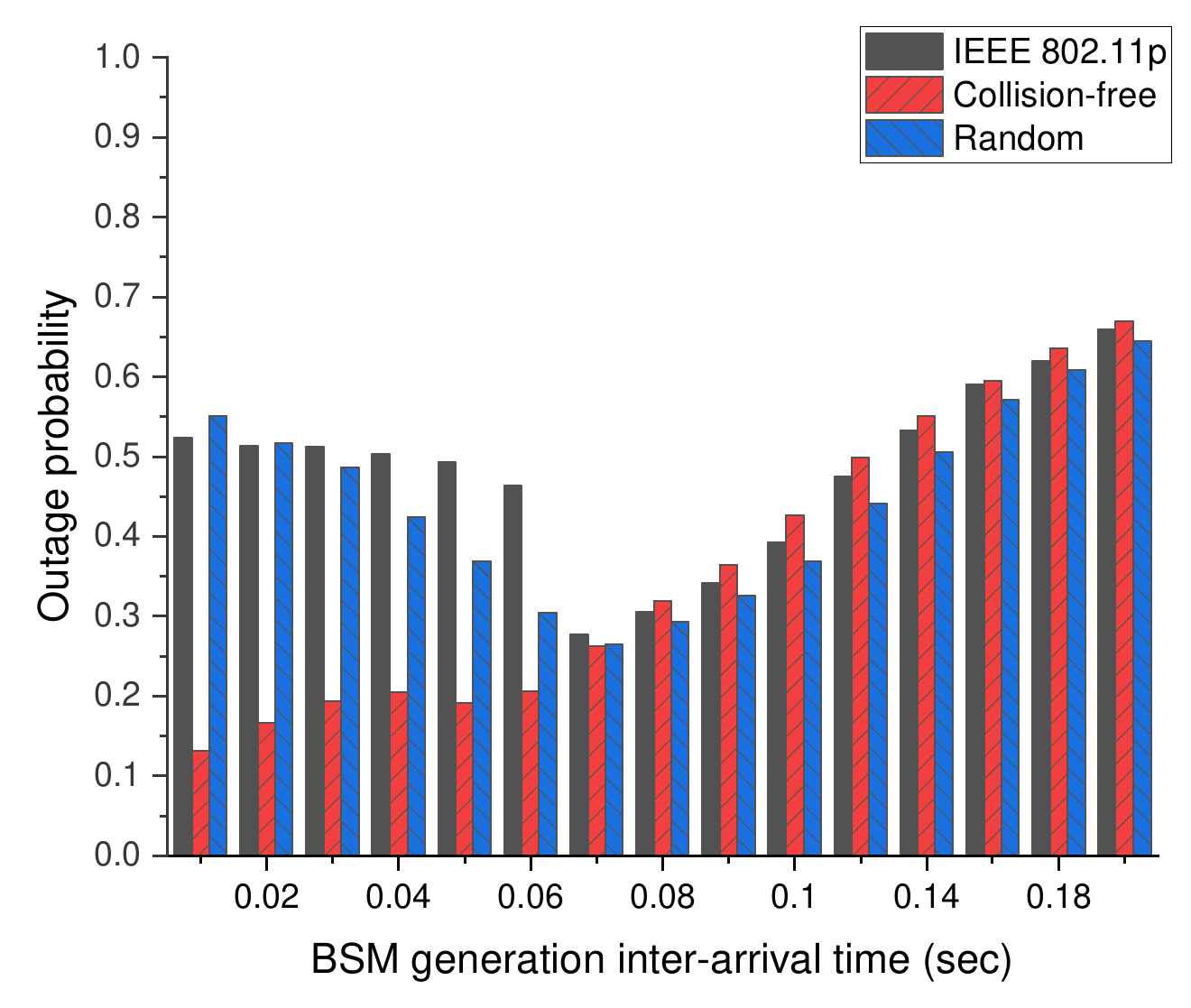}}
		\caption{Outage ratio (a: AoI versus Time, b: Outage probability versus BSM generation inter-arrival time).}
		\label{fig:outage}
	\end{center}
\end{figure}

To observe the impact of instantaneous values of AoI rather than the peak AoI, we demonstrate the outage probability of MAC schemes by targeting the desired AoI value of 100 ms \cite{wg2005report}. Outage probability definition is illustrated in Fig. \ref{fig:outage}(a). AoI at the receiving CV is at its minimum value right after the reception of a new BSM. Then, AoI increases to its maximum value until a new BSM  arrives. The time duration that AoI exceeds a certain threshold (the gray area) is referred to as the outage time, and the outage probability is equal to the ratio of the outage time over the duration of examining period.

The outage probability values are shown in Fig. \ref{fig:outage}(b). Fig. \ref{fig:outage}(b) reveals a trade off between $T_B$ and MAC delay, as we explain in the following. For small values of $T_B$, the AoI is dominated by the MAC delay for both IEEE 802.11p and the random scheme. In this region, the MAC delay decreases for higher values of $T_B$, and consequently, the AoI and the associated outage probability decrease. On the contrary, the AoI is dominated by $T_B$ for large values of $T_B$. As a result, an increase in $T_B$ results in higher AoI and the associated outage probability values. Note that no trade off is observed for the outage probability of the collision-free scheme, thanks to its low MAC delay in a large range of $T_B$ values and for high traffic region, it also outperforms both baseline methods as far as outage probability is concerned.

\begin{figure}[t]
	\centering
	\includegraphics[width=8cm]{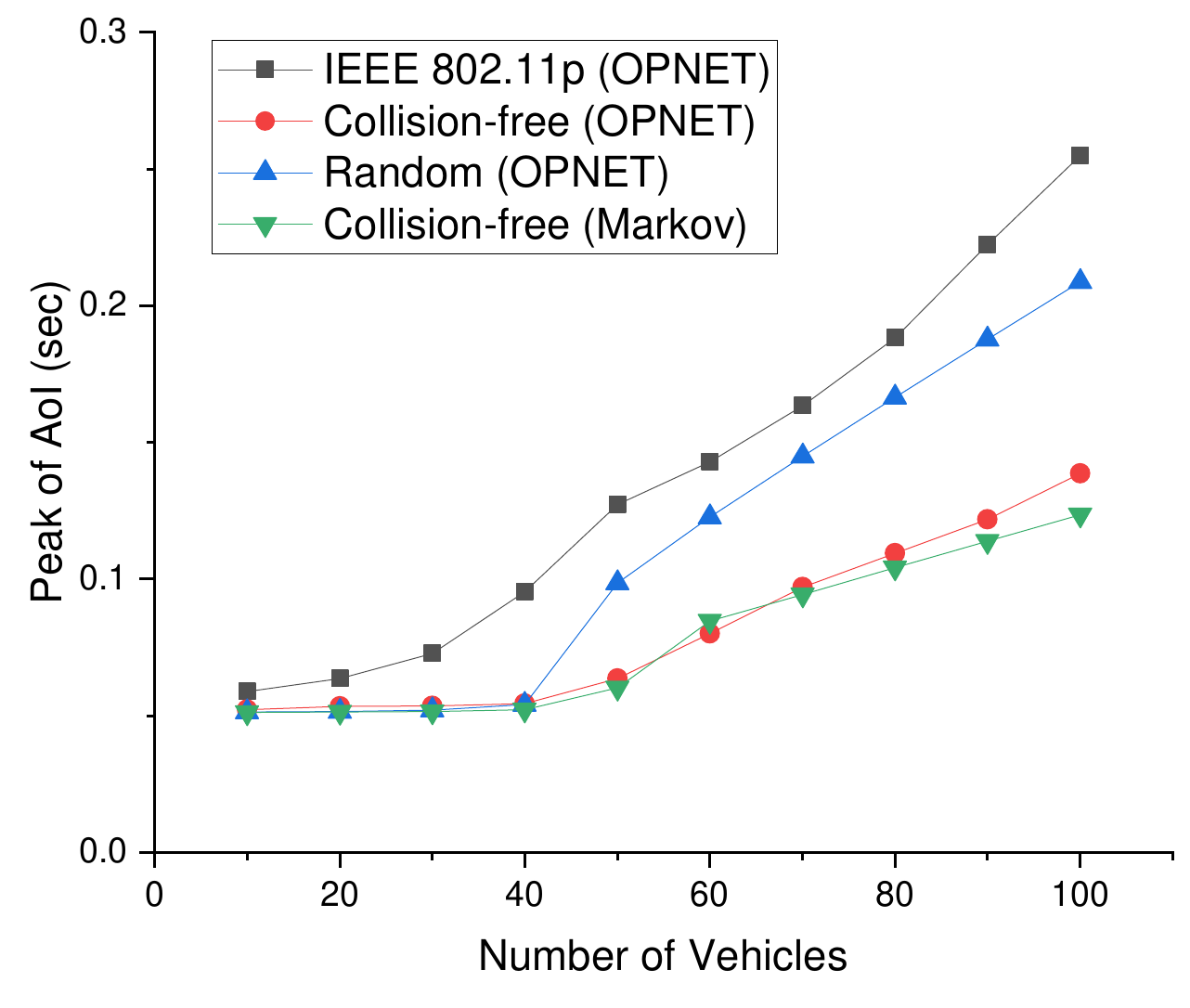}
	\caption{\textcolor{black}{Peak AoI for various number of CVs.}}
	\label{fig:scale}
\end{figure}

\textcolor{black}{We evaluate the scalability of the proposed collision-free MAC scheme by examining the peak AoI across different schemes under varying numbers of CVs. Fig.~\ref{fig:scale} depicts the peak AoI for a fixed $T_B = 50$ ms and multiple CV population sizes. When the number of CVs is small, the peak AoI remains comparable across schemes, as only a limited set of CVs share the wireless channel, thereby operating in a low-traffic regime. In contrast, when the number of CVs is large, the proposed scheme achieves a substantially lower peak AoI than both the Random and IEEE 802.11p schemes, reflecting its superior performance in high-traffic and congested conditions.}

\section{Conclusions \& Future Works}\label{conclusions_sec}
In this paper, we introduced a novel MAC scheme for achieving lower AoI values in VANETs when the transmission of BSMs is of interest.
In the proposed MAC scheme, we assign a dedicated time slot to each CV and this results in deterministic delays and collision-free transmissions. We also derived mathematical expressions for AoI of the collision-free MAC scheme by introducing a novel 2D Markov state model. The performance of the proposed MAC scheme was evaluated by extensive simulations
through OPNET and was compared with baseline methods, random MAC scheme and IEEE 802.11p. The results showed the superiority of the collision-free MAC scheme over both scenarios. Such a superiority is more pronounced for the high traffic regime.  Besides, an almost perfect match was observed between the obtained AoI from the Markov state model and OPNET results.

\textcolor{black}{Future research directions include the design of MAC schemes that mitigate the overhead of ID management, reduce reliance on a central node, and relax synchronization requirements, while preserving the collision-free operation and low-AoI advantages of the proposed scheme. Another promising line of investigation is the robustness of the scheme under intermittent communication links and low-power devices. Finally, further studies are required to address practical implementation issues, such as hardware constraints and implementation complexity, prior to successful commercialization.}




\hyphenation{op-tical net-works semi-conduc-tor}
\bibliographystyle{IEEEtran}
\bibliography{Bibliography_piri_2024-08-26}


\end{document}